\documentclass[
  prd,
  aps,
  twocolumn,
  superscriptaddress,
  floatfix,
  nofootinbib,
  amsmath,
  amssymb,
  preprintnumbers,
  10pt
]{revtex4-1}

\usepackage{graphicx}
\usepackage{dcolumn}
\usepackage{verbatim}
\usepackage{bm}
\usepackage{todonotes}
\usepackage{lmodern}

\usepackage{tikz}
\usepackage{pgfplots}
 \usepackage{amsmath,mathrsfs,graphicx,placeins,float}
 \usepackage{booktabs}
 \usepackage{multirow}
 \usepackage{pstricks}
\usepackage[caption=false]{subfig}
\usepackage{graphicx} 
\usepackage{comment}
\usepackage{amsmath,amsfonts,amssymb,mathrsfs,graphicx,epstopdf,placeins,float,comment} \usepackage[T1]{fontenc} \usepackage{xcolor} \usepackage{cancel} 
\pgfplotsset{compat=newest,every axis plot/.append style={line width=1pt}}
\usepackage[
  colorlinks=true,
  linktocpage=true,
  linkcolor=cyan,
  citecolor=cyan,
  urlcolor=blue
]{hyperref}

\hypersetup{
  colorlinks=true,
  citecolor=blue,
  linkcolor=blue,
  urlcolor=blue
}
\usepackage{tabularx}

\usepackage[compat=1.1.0]{tikz-feynman}
\usetikzlibrary{positioning}
\usetikzlibrary{positioning}

\tikzfeynmanset{
  graviton/.style={
    boson,
    double,
    double distance=1.0pt
  }
}

\definecolor{lightgray}{gray}{0.9}
\definecolor{Amber}{rgb}{1.0, 0.75, 0.0}
\definecolor{blizzardblue}{rgb}{0.67, 0.9, 0.93}

\renewcommand{\arraystretch}{1.5}

\begin{document}

\title{Yukawa-induced one-loop corrections to inflaton decay and its gravitational-wave background}

\author{Keyun Wu}
\email{wukeyun123@163.com}
\affiliation{Zhejiang Key Laboratory of Extreme Universe, Institute of Fundamental Physics and Quantum Technology,Department of Physics, School of Physical Science and Technology, Ningbo University, Ningbo, Zhejiang 315211, China}
\author{AlexKen Lee}
\email{alexkenlee@163.com}
\affiliation{Zhejiang Key Laboratory of Extreme Universe, Institute of Fundamental Physics and Quantum Technology,Department of Physics, School of Physical Science and Technology, Ningbo University, Ningbo, Zhejiang 315211, China}
\begin{abstract}
We present an initial study of Yukawa-induced one-loop effects on stochastic gravitational waves (GWs) from inflaton decay, testing the radiative stability of a standard reheating source. For a scalar inflaton coupled to Dirac fermions, we calculate the corrections to the two-body decay width and the three-body graviton-energy spectrum. For the benchmarks considered, tree--loop interference suppresses both rates, with stronger suppression at larger Yukawa coupling. The relative corrections are nearly equal over most of the sampled graviton-energy range and largely cancel in the graviton spectrum normalized by the two-body width, leaving a small residual of either sign. We incorporate the corrected rates into the coupled Boltzmann and Friedmann equations and evolve the tree-level and loop-corrected systems separately through continuous reheating and residual inflaton decays. This includes changes in the inflaton lifetime, emission history, and graviton redshift. For the weak-coupling reheating benchmarks, the resulting present-day GW spectra remain nearly indistinguishable on logarithmic axes. These results provide a quantitative benchmark for the radiative robustness of inflaton-decay GW predictions in the studied regime.
\end{abstract}
\maketitle

\section{Introduction}
During perturbative reheating, the inflaton transfers its energy to lighter particles~\cite{Giudice:2000ex,Kofman:1997yn}, and its decay can be accompanied by graviton bremsstrahlung. The accumulated radiation forms a stochastic gravitational-wave (GW) background whose spectrum carries information about the decay interaction and expansion history~\cite{Nakayama:2018ptw,Huang:2019lgd}. Subsequent studies have refined the graviton-emission rates, extended the analysis to different final states and inflaton potentials, and examined the relation between decay, annihilation, and scattering sources~\cite{Barman:2023ymn,Barman:2023rpg,Bernal:2023wus,Xu:2024fjl,Kanemura:2023pnv,Hu:2024awd,Inui:2024wgj,Jiang:2024akb,Lee:2025lyk,Lee:2026fpg,Tokareva:2023mrt,Choi:2024ilx}. A treatment spanning inflation and reheating further clarifies how these microscopic sources contribute to the present-day GW spectrum~\cite{Xu:2025wjq}. Related studies examine particle production during reheating~\cite{Clery:2021bwz,Kaneta:2024yyn,Wang:2025lmf}, thermal GW production~\cite{Mukaida:2026bdh,Bernal:2024jim},
phase-transition sources~\cite{Mantziris:2024uzz,Banik:2025olw,Ai:2025fqw}, and other cosmological GW
signatures~\cite{Wang:2025mtq,Datta:2024jiv,Blasi:2024vew}.

Beyond reheating, a growing body of work applies loop amplitudes and effective field theory methods to gravitational light deflection~\cite{Bjerrum-Bohr:2014zsa,Bjerrum-Bohr:2016hpa,Ma:2025ujo}, compact-binary dynamics~\cite{Bern:2019nnu,Bern:2021dqo}, and quantum effects on black hole geometries and shadows~\cite{Wang:2025fmz}. These developments illustrate how explicit loop calculations can reveal contributions absent from a leading approximation and test its range of validity. For inflaton-decay bremsstrahlung, tree-level calculations underpin the existing predictions, while the radiative stability of the normalized emission spectrum remains comparatively less explored. Studies of loop-induced inflaton decay into two gravitons~\cite{Xu:2024fjl} address a distinct production channel, leaving corrections to the bremsstrahlung amplitude and its normalization as a separate problem.

The torsion-induced four-fermion interaction provides one concrete setting for investigating such corrections~\cite{Lee:2026dfg}. This dimension-six contact operator has a natural origin in Einstein--Cartan gravity~\cite{Kibble:1961ba}, but its presence depends on the gravitational framework. A complementary test is supplied by the dimension-four Yukawa interaction already responsible for inflaton decay in a standard fermionic reheating model. Its loop corrections arise within the same matter interaction used at tree level, with their relative size controlled by the Yukawa coupling. Propagating scalar and fermion lines generate momentum-dependent vertex and box contributions, making the survival of a common correction in the normalized graviton spectrum a nontrivial dynamical question.

This motivates three related tests. First, the radiative stability of the normalized GW source must be assessed by comparing the two-body width with the three-body differential rate: a common correction can cancel, while their difference can change the emitted spectrum. Second, corrections to the absolute decay rates must be followed into the inflaton lifetime, emission history, and redshift, separating these effects from changes in the microscopic spectral shape. Third, the reliability of tree-level benchmarks should be quantified by checking perturbative control in each decay channel together with the assumed reheating hierarchy. A small final GW correction can then be established within a specified regime, rather than inferred solely from a nominal loop suppression factor.

In this work, we consider a real scalar inflaton coupled to a Dirac fermion through $\mathcal L_Y=-y_\psi\varphi\bar\psi\psi$ and evaluate the Yukawa-induced one-loop contributions to $\varphi\to\psi\bar\psi$ and $\varphi\to\psi\bar\psi G$. We use vacuum decay rates, dimensional regularization, and $\overline{\mathrm{MS}}$ ultraviolet subtraction, retaining the tree--loop interference and omitting external-leg residue corrections in both channels. The corrected rates are then incorporated into the coupled Boltzmann and Friedmann equations through continuous reheating and the subsequent residual inflaton decays. For the benchmarks considered, both channels receive negative relative corrections that nearly cancel in the normalized emission spectrum over most of the sampled graviton-energy range. After evolving the tree level and NLO backgrounds separately, the present-day GW spectra remain nearly indistinguishable on logarithmic axes for the weak couplings compatible with the adopted reheating hierarchy.

The remainder of this paper is organized as follows. Section~\ref{Section2decay} derives the Yukawa-induced one-loop corrections to the two body decay width and the three-body graviton-energy spectrum. Section~\ref{Section3NumericalResults} analyzes the relative corrections and the normalized decay spectrum, and computes the present-day GW spectra from continuous reheating. Section~\ref{Section4Conclusion} summarizes the results and discusses their limitations and future extensions. Appendices~\ref{AppendixPVReduction}-\ref{AppendixFeynmanRules} collect the PV conventions, amplitude reductions, ultraviolet subtraction, graviton polarization sum, and relevant Feynman rules.

\section{One-Loop Corrections to the Two- and Three-Body Decays}
\label{Section2decay}
After inflation, the inflaton oscillates about the minimum of its potential and transfers its energy to lighter particles through perturbative decays. We focus on the fermionic channel, with the matter Lagrangian
\begin{align}
\label{YukawaMatterLagran}
  \mathcal L_{\mathrm{mat}}
  ={}&\frac12\partial_\mu\varphi\,\partial^\mu\varphi
      -V(\varphi)
      \nonumber\\
    &+\bar\psi(i\gamma^\mu\partial_\mu-m_\psi)\psi
      -y_\psi\varphi\bar\psi\psi.
\end{align}
Here $\varphi$ is the real scalar inflaton, $\psi$ is a Dirac fermion of mass $m_\psi$, and $y_\psi$ is a real, dimensionless Yukawa coupling. Choosing the vacuum at $\varphi=0$, we define the inflaton mass by $M^2=V''(0)$ and approximate $V(\varphi)\simeq M^2\varphi^2/2$ in the oscillatory regime. The condensate can then be treated as nonrelativistic inflaton quanta of mass $M$, whose decay into a fermion- antifermion pair is allowed for $M>2m_\psi$. This local quadratic approximation does not specify the potential during inflation.

We assume minimal coupling to Einstein gravity. For the local decay amplitudes, we expand $g_{\mu\nu}=\eta_{\mu\nu}+\kappa h_{\mu\nu}$, where $\eta_{\mu\nu}=\mathrm{diag}(1,-1,-1,-1)$, $\kappa=2/M_P$, $M_P$ is the reduced Planck mass, and $h_{\mu\nu}$ is the canonically normalized graviton field. The leading graviton--matter interaction is
\begin{equation}
\label{MatterGravitonInt}
  \mathcal L_{h\mathrm{mat}}
  =-\frac{\kappa}{2}h_{\mu\nu}T_{\mathrm{mat}}^{\mu\nu},
\end{equation}
with $T_{\mathrm{mat}}^{\mu\nu}$ the symmetric energy-momentum tensor of Eq.~\eqref{YukawaMatterLagran}, including the Yukawa interaction. This universal coupling permits graviton bremsstrahlung in inflaton decay. We retain the leading order in $\kappa$ and calculate the one loop corrections generated by $y_\psi$.

In this section, we evaluate the Yukawa-induced one-loop corrections to the two-body decay
\begin{equation}
  \varphi(k)\to\psi(p,s)+\bar{\psi}(q,s'),
  \qquad k=p+q,
\end{equation}
and to the radiative three-body decay
\begin{equation}
  \varphi(k)\to\psi(p,s)+\bar{\psi}(q,s')+G(\ell,\lambda),\quad k=p+q+\ell.
\end{equation}
The external particles are taken on shell,
\begin{equation}
  k^2=M^2,
  \qquad
  p^2=q^2=m_\psi^2,
  \qquad
  \ell^2=0.
\end{equation}

We use dimensional regularization with $D=4-2\epsilon$~\cite{tHooft:1972tcz} and subtract the UV poles in the $\overline{\mathrm{MS}}$~\cite{Bardeen:1978yd} scheme. External-leg residue (LSZ) corrections are omitted in both decay channels. Within this approximation, the NLO results include the tree-level contribution and its interference with the UV-subtracted one-loop amplitude. Our Passarino--Veltman (PV)~\cite{Passarino:1978jh,Denner:1991kt} conventions are given in Appendix~\ref{AppendixPVReduction}. The relevant Feynman rules are collected in Appendix~\ref{AppendixFeynmanRules}.

\subsection{Two-Body Decay Channel}
\label{Section2TwoBodydecay}
\begin{figure}[H]
  \centering
  \includegraphics[width=1.1\linewidth]{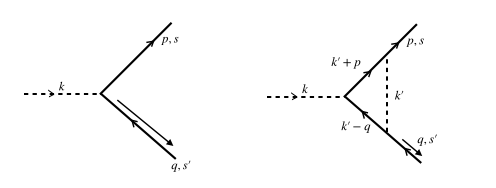}
  \caption{
    Tree-level and one-loop vertex diagrams contributing to the
    Yukawa-mediated two-body decay
    $\varphi\to\psi\bar{\psi}$.
  }
  \label{Fig1:TwoBodydecay}
\end{figure}

The tree-level and one-loop vertex diagrams contributing to the two-body decay are shown in Fig.~\ref{Fig1:TwoBodydecay}. Throughout this subsection, the NLO correction to the decay width refers to the interference between the tree-level amplitude and the renormalized one-loop amplitude.

We consider a real scalar inflaton $\varphi$ of mass $M$ coupled to a Dirac fermion $\psi$ of mass $m$. Their Yukawa interaction is
\begin{equation}
  \mathcal L_Y=-y_\psi\varphi\bar\psi\psi.
\end{equation}
We calculate the Yukawa-induced one-loop correction for decay $\varphi\to\psi\bar\psi$. For brevity, we write $m\equiv m_\psi$ below. The tree-level amplitude is
\begin{equation}
  i\mathcal M_{\mathrm{tree}}^{(0)}
  =-iy_\psi\,\bar u(p,s)v(q,s').
  \label{TwoBodyAmpTree}
\end{equation}
The superscripts $(0)$ and $(1)$ label the two-body and radiative three-body channels, respectively. The perturbative order is indicated by the labels ``tree'', ``one-loop'', and ``NLO''.

The unrenormalized one-loop amplitude is proportional to the tree-level amplitude,
\begin{equation}
  i\mathcal M_{\mathrm{one-loop,bare}}^{(0)}
  =
  -i\mathcal M_{\mathrm{tree}}^{(0)}
  \left[
    \frac{y_\psi^2}{16\pi^2}
    F_2^{\mathrm{bare}}(M^2,m^2;\mu_R)
  \right].
  \label{TwoBodydecayAmpLoop}
\end{equation}
Passarino--Veltman reduction gives
\begin{align}
  F_2^{\mathrm{bare}}
  ={}&
  B_0(M^2;m^2,m^2)
  \nonumber\\
  &+(4m^2+M^2)
  C_0(\mathcal K_C;\mathcal M_C)
  \nonumber\\
  &+8m^2
  C_1(\mathcal K_C;\mathcal M_C).
\end{align}
Here $B_0$ and $C_0$ are the scalar two-point and three-point functions. The coefficient $C_1$ appears in the rank-one triangle decomposition. The ordered sets $\mathcal K_C$ and $\mathcal M_C$ contain the kinematic invariants and internal squared masses, respectively. Their ordering and our PV conventions are given in Appendix~\ref{AppendixPVconventions}.

For a rank-$P$ one-loop $N$-point integral, superficial power counting gives~\cite{Denner:1991kt}
\begin{equation}
  \omega_{\mathrm{UV}}=D+P-2N.
\end{equation}
A negative value implies UV convergence, while a nonnegative value permits a UV divergence. In four dimensions, $B_0$ is logarithmically UV divergent, whereas $C_0$ and $C_1$ are UV finite. Thus, the UV pole of $F_2^{\mathrm{bare}}$ is entirely contained in $B_0$.

With $D=4-2\epsilon$, we write
\begin{equation}
  B_0(p^2;m_1^2,m_2^2)
  =
  \Delta_{\mathrm{UV}}
  +B_0^{\mathrm{fin}}(p^2;m_1^2,m_2^2;\mu_R^2),
\end{equation}
where
\begin{equation}
  \Delta_{\mathrm{UV}}
  =
  \frac{1}{\epsilon}
  -\gamma_{\mathrm E}
  +\ln(4\pi).
\end{equation}
The $\overline{\mathrm{MS}}$ subtraction removes $\Delta_{\mathrm{UV}}$ and gives the finite form factor,
\begin{equation}
  F_2^{\mathrm{ren}}
  =
  \lim_{\epsilon\to0}
  \left[
    F_2^{\mathrm{bare}}-\Delta_{\mathrm{UV}}
  \right].
\end{equation}
Its explicit expression is
\begin{align}
  F_2^{\mathrm{ren}}
  ={}&
  (4m^2+M^2)
  C_0(m^2,M^2,m^2,M^2,m^2,m^2)
  \nonumber\\
  &+8m^2
  C_1(m^2,M^2,m^2,M^2,m^2,m^2)
  \nonumber\\
  &+\ln\left(\frac{\mu_R^2}{m^2}\right)+2
  \nonumber\\
  &+\sqrt{1-\frac{4m^2}{M^2}}\,
  \ln\left(
    \frac{\sqrt{M^4-4m^2M^2}+2m^2-M^2}
         {2m^2}
  \right).
  \label{TwoBodyRenF2}
\end{align}
Replacing $F_2^{\mathrm{bare}}$ with $F_2^{\mathrm{ren}}$ in Eq.~\eqref{TwoBodydecayAmpLoop} gives the renormalized one-loop amplitude.  Below, $\mathcal M_{\mathrm{one-loop}}^{(0)}$ denotes this renormalized amplitude.

The two-body amplitude through one-loop order is
\begin{equation}
  i\mathcal M_{\mathrm{tree+one-loop}}^{(0)}
  =
  i\mathcal M_{\mathrm{tree}}^{(0)}
  +i\mathcal M_{\mathrm{one-loop}}^{(0)}
  +\mathcal O(\text{two-loop}).
\end{equation}
The spin-summed squared amplitude through NLO is
\begin{align}
  \left.
  \sum_{\mathrm{spins}}
  \left|\mathcal M_{\varphi\to\psi\bar\psi}\right|^2
  \right|_{\mathrm{NLO}}
  ={}&
  \sum_{\mathrm{spins}}
  \left|\mathcal M_{\mathrm{tree}}^{(0)}\right|^2
  \nonumber\\
  &+2\,\mathrm{Re}\left[
    \sum_{\mathrm{spins}}
    \left(\mathcal M_{\mathrm{tree}}^{(0)}\right)^*
    \mathcal M_{\mathrm{one-loop}}^{(0)}
  \right]
  \nonumber\\
  &+\mathcal O(\mathrm{NNLO}).
\end{align}
The virtual NLO correction is the interference between the tree-level and renormalized one-loop amplitudes. The squared one-loop contribution and the interference between the tree-level and two-loop amplitudes enter at NNLO and are omitted.

The corresponding decay widths are
\begin{align}
  \Gamma_{\mathrm{tree}}^{(0)}
  &=
  \frac{y_\psi^2(M^2-4m^2)^{3/2}}{8\pi M^2},
  \\
  \Gamma_{\mathrm{NLO}}^{(0)}
  &=
  \Gamma_{\mathrm{tree}}^{(0)}(1+\delta_2),
\end{align}
where
\begin{align}
  \delta_2
  &=
  -\frac{y_\psi^2}{8\pi^2}
  \mathrm{Re}\,F_2^{\mathrm{ren}}
  \nonumber\\
  &=
  -\frac{y_\psi^2}{8\pi^2M}\,
  \mathrm{Re}\bigg[
    (4m^2M+M^3)C_0
    \nonumber\\
  &\qquad
    +M\left(
      8m^2C_1
      +\ln\left(\frac{\mu_R^2}{m^2}\right)+2
    \right)
    \nonumber\\
  &\qquad
    +\sqrt{M^2-4m^2}\,
    \ln\left(
      \frac{M(\sqrt{M^2-4m^2}-M)}{2m^2}+1
    \right)
  \bigg].
  \label{Delta2Value}
\end{align}
The arguments of $C_0$ and $C_1$ are those shown in Eq.~\eqref{TwoBodyRenF2}.

\subsection{Differential Three-Body Decay Rate}
\label{Section2ThreeBodydecay}

We now calculate the Yukawa-induced one-loop correction to the graviton energy spectrum in $\varphi(k)\to\psi(p,s)\bar\psi(q,s')G(\ell,\lambda)$. The kinematic and renormalization conventions are the same as in the two-body calculation.

A total of 24 one-loop diagrams contribute to this process. The tree-level diagrams and six sample one-loop diagrams are shown in Fig.~\ref{Fig2:ThreewoBodydecay}. Details of the calculation for diagrams (2) and (3) are given in  Appendix~\ref{AppendixPVThreeoBodyReduction}.

\begin{figure}[htbp]
  \centering
  \includegraphics[width=\linewidth]{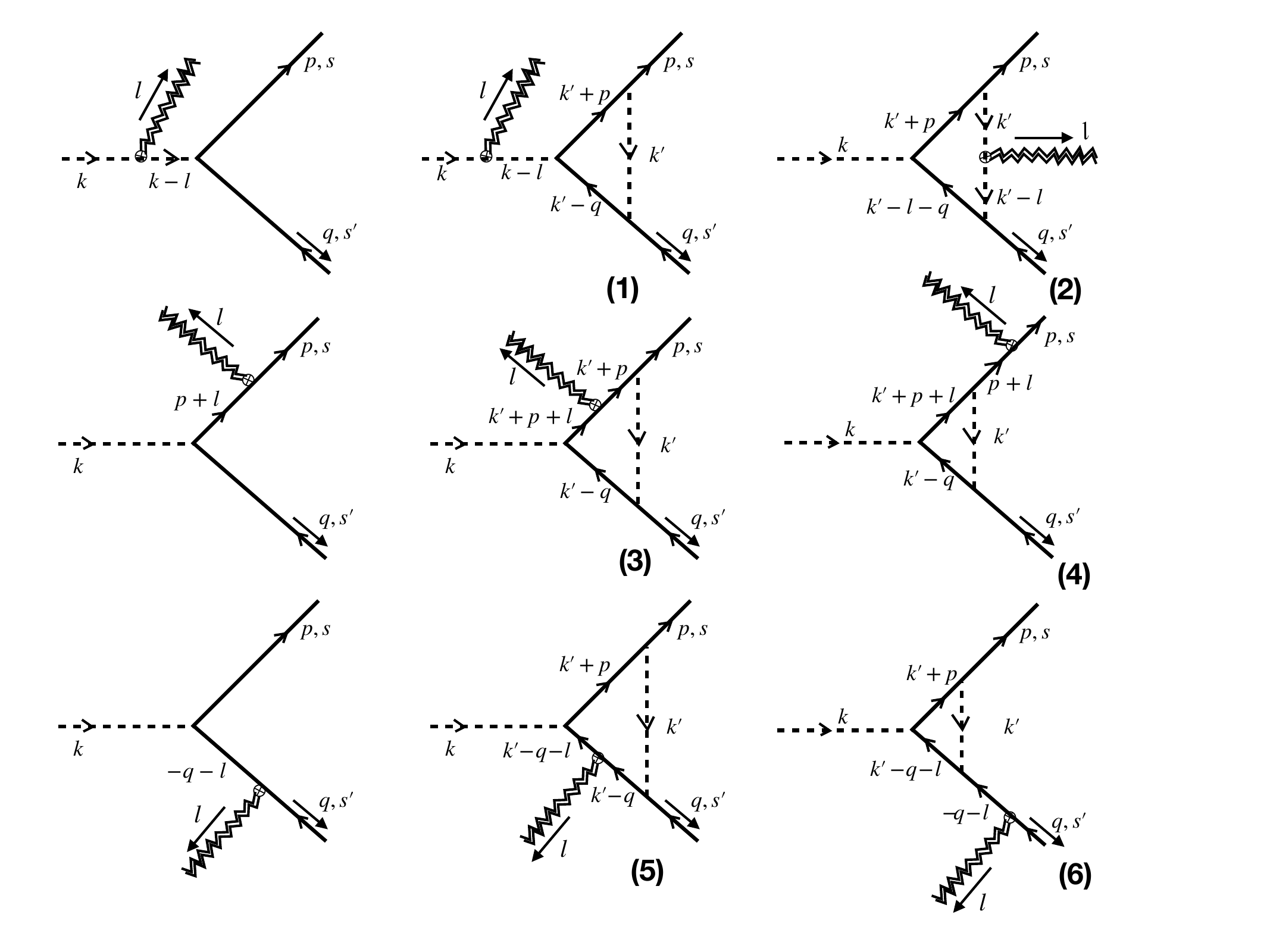}
  \caption{
    Tree-level diagrams (left column) and six sample
    one-loop diagrams (1)--(6) for
    $\varphi\to\psi\bar\psi G$.
    The remaining one-loop diagrams are given in
    Appendix~\ref{AppendixPVThreeBodydecay}.
  }
  \label{Fig2:ThreewoBodydecay}
\end{figure}

The three-body invariant masses are
\begin{equation}
  s=(p+q)^2,
  \qquad
  t=(p+\ell)^2,
  \qquad
  u=(q+\ell)^2,
\end{equation}
with
\begin{equation}
  s+t+u=M^2+2m^2.
\end{equation}

We evaluate the tree-level amplitude in the inflaton rest frame. The polarization conventions and graviton polarization sum are given in Appendix~\ref{AppendixGP}. The tree-level amplitude is
\begin{align}
  i\mathcal M_{\mathrm{tree}}^{(1)}
  ={}&
  \frac{i\kappa y_\psi}{2}
  \epsilon_{\mu\nu}^{*}(\ell,\lambda)
  \bar u(p,s)
  \bigg[
    \frac{
      p^\mu\gamma^\nu
      \left(\cancel{k}+2m\mathbf 1\right)
    }{t-m^2}
    \nonumber\\
  &\hspace{1.3cm}
    +
    \frac{
      \left(\cancel{k}-2m\mathbf 1\right)
      q^\mu\gamma^\nu
    }{u-m^2}
  \bigg]
  v(q,s').
\end{align}

At one-loop order, we reduce the tensor integrals to PV functions and sum the diagrammatic contributions. Using the on-shell conditions and graviton polarization properties, the unrenormalized amplitude takes the form
\begin{align}
  i\mathcal M_{\mathrm{loop}}^{(1)}
  ={}&
  \frac{i\kappa y_\psi^3}{16\pi^2}
  \epsilon_{\mu\nu}^{*}(\ell,\lambda)
  \bar u(p,s)
  \bigg\{
    \gamma^\mu\cancel{\ell}
    \left(a_1p^\nu-a_2q^\nu\right)
    \nonumber\\
  &\quad
    +\gamma^\mu
    \left(b_1p^\nu-b_2q^\nu\right)
    \nonumber\\
  &\quad
    +\left(
      c_1p^\mu q^\nu
      +c_2p^\mu p^\nu
      +c_3q^\mu q^\nu
    \right)\mathbf 1
    \nonumber\\
  &\quad
    +\cancel{\ell}
    \left(
      d_1p^\mu q^\nu
      +d_2p^\mu p^\nu
      -d_3q^\mu q^\nu
    \right)
  \bigg\}
  v(q,s').
  \label{ThreeBodyAmpLoop}
\end{align}
The unrenormalized form factors $a_i$, $b_i$, $c_i$, and $d_i$ are combinations of scalar PV functions and tensor coefficients. They depend on the kinematic invariants, particle masses, and renormalization scale $\mu_R$. The common factor $i\kappa y_\psi^3/(16\pi^2)$ has been extracted.

With the sign convention in Eq.~\eqref{ThreeBodyAmpLoop}, the form factors satisfy
\begin{align}
  a_2(t,u)&=a_1(u,t),
  &
  b_2(t,u)&=b_1(u,t),
  \nonumber\\
  c_3(t,u)&=c_2(u,t),
  &
  d_3(t,u)&=d_2(u,t),
  \nonumber\\
  c_1(t,u)&=c_1(u,t),
  &
  d_1(t,u)&=-d_1(u,t).
\end{align}
Here the dependence on $s$, the masses, and $\mu_R$ is suppressed.

We renormalize the summed amplitude using the same $\overline{\mathrm{MS}}$ prescription as in the two-body calculation. The subtraction procedure and UV pole coefficients are given in Appendix~\ref{AppendixPVUVsubtraction}. The finite form factors are denoted by $\hat a_i$, $\hat b_i$, $\hat c_i$, and $\hat d_i$. Replacing the unrenormalized form factors in Eq.~\eqref{ThreeBodyAmpLoop} with these finite counterparts gives $\mathcal M_{\mathrm{loop,ren}}^{(1)}$.

We perform the Dirac algebra and tensor reduction with \texttt{FeynCalc}~\cite{Shtabovenko:2016sxi}. The finite PV functions are evaluated numerically with \texttt{LoopTools}~\cite{Hahn:1998yk}. The interference between $\mathcal M_{\mathrm{loop,ren}}^{(1)}$ and $\mathcal M_{\mathrm{tree}}^{(1)}$ gives the NLO correction. Through order $\kappa^2y_\psi^4$, the spin- and polarization-summed squared amplitude is
\begin{align}
  \mathcal W_{\mathrm{NLO}}
  ={}&
  \sum_{\mathrm{spins,pol.}}
  \left|\mathcal M_{\mathrm{tree}}^{(1)}\right|^2
  \nonumber\\
  &+
  2\,\mathrm{Re}
  \sum_{\mathrm{spins,pol.}}
  \left(\mathcal M_{\mathrm{tree}}^{(1)}\right)^*
  \mathcal M_{\mathrm{loop,ren}}^{(1)}.
\end{align}
The squared one-loop contribution and the interference between the tree-level and two-loop amplitudes are of order $\kappa^2y_\psi^6$. They enter at NNLO in the Yukawa expansion and are omitted.

In the inflaton rest frame, $E_\ell=\ell^0$ and $E_p=p^0$. The differential decay rate is
\begin{equation}
  \frac{d\Gamma_{\mathrm{NLO}}^{(1)}}{dE_\ell}
  =
  \frac{1}{64\pi^3M}
  \int_{E_p^-}^{E_p^+}
  dE_p\,
  \mathcal W_{\mathrm{NLO}}(s,t,u),
\end{equation}
with
\begin{equation}
  E_p^\pm
  =
  \frac{M-E_\ell}{2}
  \pm
  \frac{E_\ell}{2}
  \sqrt{
    1-\frac{4m^2}{M^2-2ME_\ell}
  }.
\end{equation}
For each graviton energy in the physical range $0<E_\ell<(M^2-4m^2)/(2M)$, we integrate numerically over $E_p$ to obtain the NLO spectrum.

\section{Numerical Results and Gravitational-Wave Signals}
\label{Section3NumericalResults}
\subsection{Numerical Results for the Decay Rates}
\label{Section3DecayRates}
We compare the loop corrections to the two-body width and the three-body differential rate. Their relative sizes determine the correction to the normalized decay spectrum, which enters the GW calculation in Sec.~\ref{Section3GW}.

\begin{figure}[htbp]
  \centering
  \includegraphics[width=0.9\linewidth]{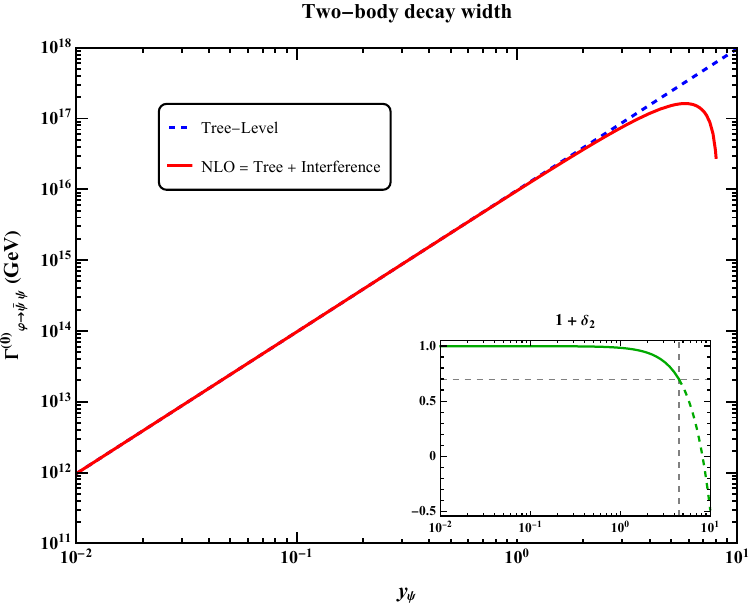}
  \caption{
  Two-body decay width as a function of $y_\psi$. The blue dashed and red solid curves show the tree-level and NLO results, respectively. The inset shows $1+\delta_2$. The gray dashed lines mark a $30\%$ suppression ($\delta_2=-0.3$) at $y_\psi\simeq4.5$, serving as  reference for the correction size.
}
  \label{Fig3:TwowoBodydecaywidth}
\end{figure}

We use the following benchmark parameters for the numerical decay calculations:
\begin{equation}
\begin{aligned}
  M&=0.1M_P,
  \qquad m=10^{-6}M_P,
  \\
  \mu_R&=M,
  \qquad E_{\min}=10^8\,\mathrm{GeV}.
\end{aligned}
\label{BenchmarkValue}
\end{equation}
Here $E_{\min}$ is the lower graviton-energy cutoff used in the three-body calculation. We first compare the tree-level and NLO two-body decay widths as functions of the Yukawa coupling $y_\psi$ in Fig.~\ref{Fig3:TwowoBodydecaywidth}. The relative loop correction $\delta_2(y_\psi)$ is defined by
\begin{equation}
  \frac{\Gamma_{\mathrm{NLO}}^{(0)}}
       {\Gamma_{\mathrm{tree}}^{(0)}}
  =1+\delta_2(y_\psi).
  \label{Delta2Value2}
\end{equation}

The tree-level width scales as $y_\psi^2$, whereas the negative tree--loop interference scales as $y_\psi^4$. The truncated NLO width therefore takes the form
\begin{equation}
  \Gamma_{\mathrm{NLO}}^{(0)}
  =A y_\psi^2\left(1-cy_\psi^2\right),
\end{equation}
where $A>0$ is the tree-level coefficient, independent of $y_\psi$. For the chosen benchmark, $c\simeq0.0149$, giving $\delta_2=-cy_\psi^2$.

At small couplings, the correction is small and the two curves nearly overlap. As $y_\psi$ increases, the negative interference grows faster than the tree-level contribution, causing the NLO width to turn over. The maximum occurs near $y_\psi\simeq5.8$, where the interference cancels half of the tree-level contribution and perturbative control is already weakened. Near $y_\psi\simeq8.2$, the cancellation becomes complete. The truncated width becomes negative at larger couplings, signaling the breakdown of the fixed-order approximation. The ratio shown in the inset makes this growing cancellation explicit. Reliable perturbative predictions require $|\delta_2|\ll1$. If we require the loop correction to remain below $30\%$ of the tree-level width, the coupling must satisfy
\begin{equation}
  |\delta_2|=cy_\psi^2<0.3
  \quad\Longrightarrow\quad
  y_\psi<\sqrt{\frac{0.3}{c}}\simeq4.5.
\end{equation}
This threshold serves as a practical criterion for the correction size.

We next examine the relative one-loop correction to the three-body differential decay rate. The NLO rate is written as
\begin{equation}
  \frac{d\Gamma_{\mathrm{NLO}}^{(1)}}{dE_\ell}
  =
  \frac{d\Gamma_{\mathrm{tree}}^{(1)}}{dE_\ell}
  \left[1+\delta_3(E_\ell,y_\psi)\right],
\end{equation}
where
\begin{equation}
  \delta_3(E_\ell,y_\psi)
  \equiv
  \frac{d\Gamma_{\mathrm{Int}}^{(1)}/dE_\ell}
       {d\Gamma_{\mathrm{tree}}^{(1)}/dE_\ell}.
  \label{Delta3}
\end{equation}
Here $d\Gamma_{\mathrm{Int}}^{(1)}/dE_\ell$ is the interference contribution between the tree-level and renormalized one-loop amplitudes.

\begin{figure}[htbp]
  \centering
  \includegraphics[width=\linewidth]{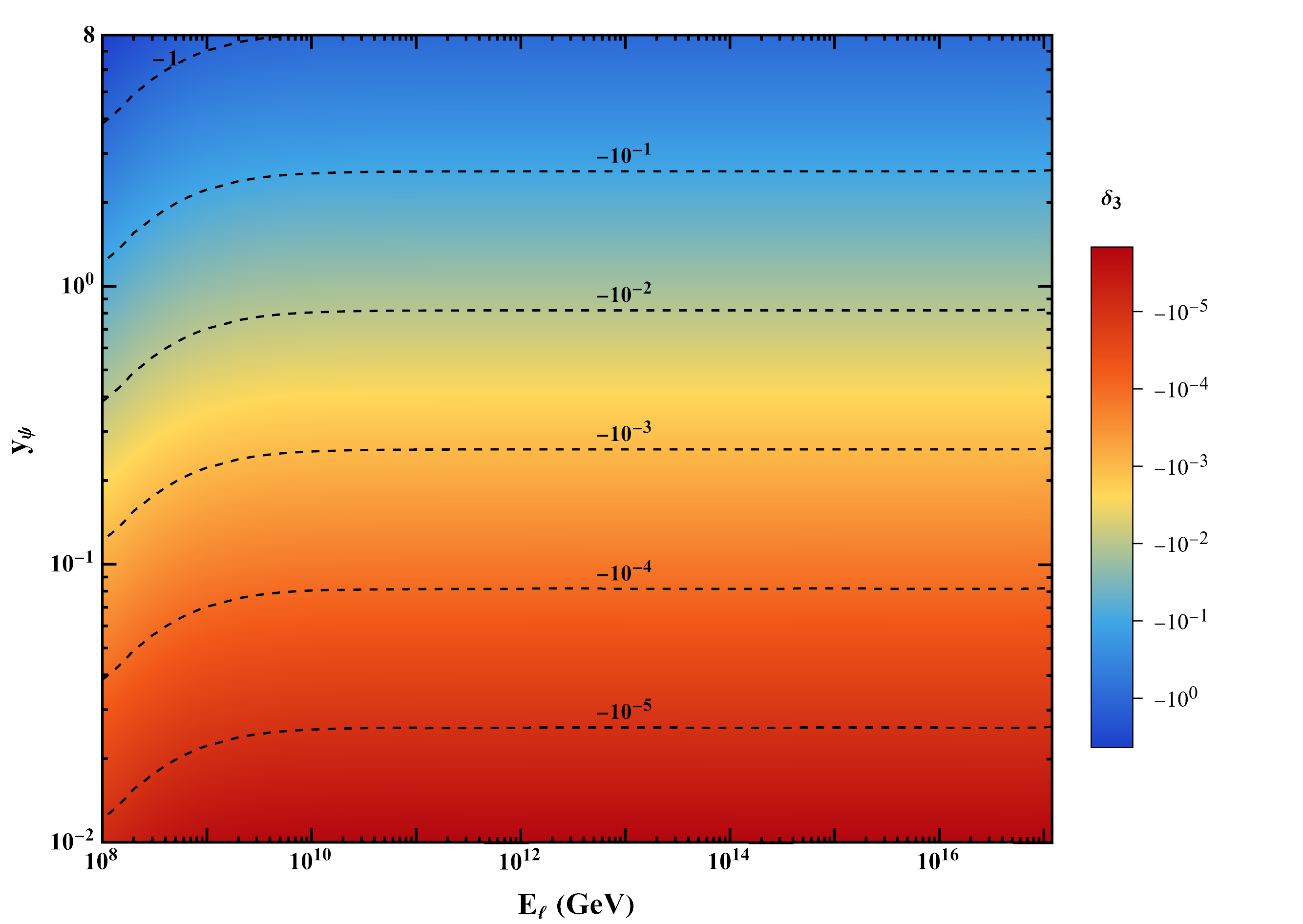}
  \caption{
    Relative one-loop correction $\delta_3$ to the three-body differential decay rate in the $(E_\ell,y_\psi)$ plane. The benchmark parameters are given in Eq.~\eqref{BenchmarkValue}. The dashed contours show constant values of $\delta_3$. The contour $\delta_3=-1$ marks a vanishing truncated NLO rate.
  }
  \label{Fig4:ThreewoBodydecaywidth}
\end{figure}

Figure~\ref{Fig4:ThreewoBodydecaywidth} shows the dependence of $\delta_3$ on $E_\ell$ and $y_\psi$. The correction is negative throughout the displayed range, so the interference suppresses the three-body differential rate. Its magnitude scales as $y_\psi^2$ at fixed energy. The nearly horizontal contours show weak energy dependence over most of the range, with stronger suppression near the lower energy boundary.

\begin{figure}[htbp]
  \centering
  \includegraphics[width=0.95\linewidth]{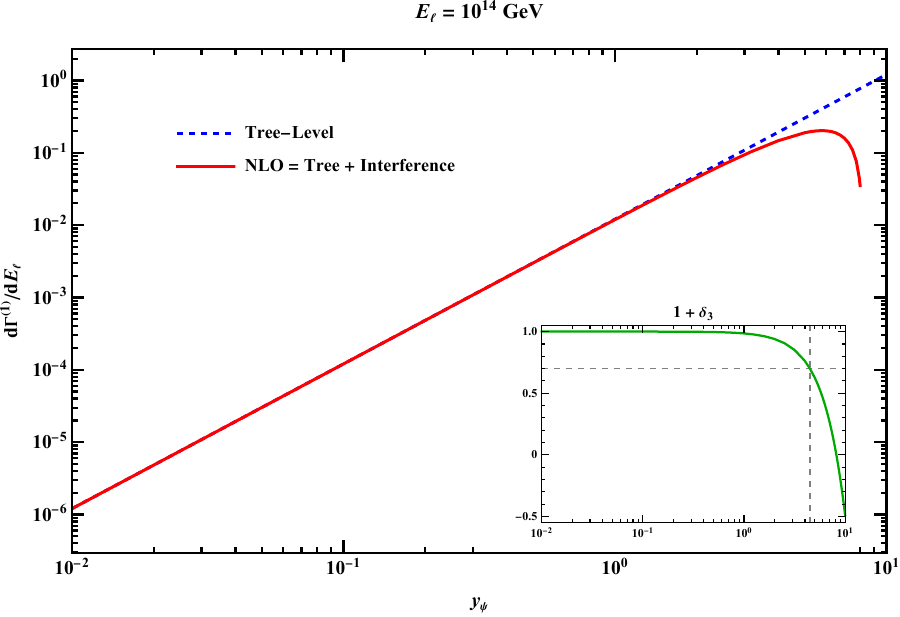}
  \caption{
    Three-body differential decay rate as a function of $y_\psi$ at $E_\ell=10^{14}\,\mathrm{GeV}$. The blue dashed and red solid curves show the tree-level and NLO results, respectively. The inset shows their ratio, $1+\delta_3$. The gray dashed lines mark a $30\%$ suppression ($\delta_3=-0.3$) at $y_\psi\simeq4.5$, serving as a reference for the correction size. The benchmark parameters are given in
    Eq.~\eqref{BenchmarkValue}.
  }
  \label{Fig5:ThreewoBodydecaywidthE14}
\end{figure}

To illustrate the coupling dependence, we fix $E_\ell=10^{14}\,\mathrm{GeV}$. Figure~\ref{Fig5:ThreewoBodydecaywidthE14} shows the same pattern as the two-body width. The tree-level and NLO curves nearly overlap at small couplings. As $y_\psi$ increases, the negative interference grows faster than the tree-level contribution and eventually causes the truncated NLO rate to turn over. This turnover occurs where the relative correction is already large and perturbative control is weakened.

\begin{figure}[htbp]
  \centering
  \includegraphics[width=\linewidth]{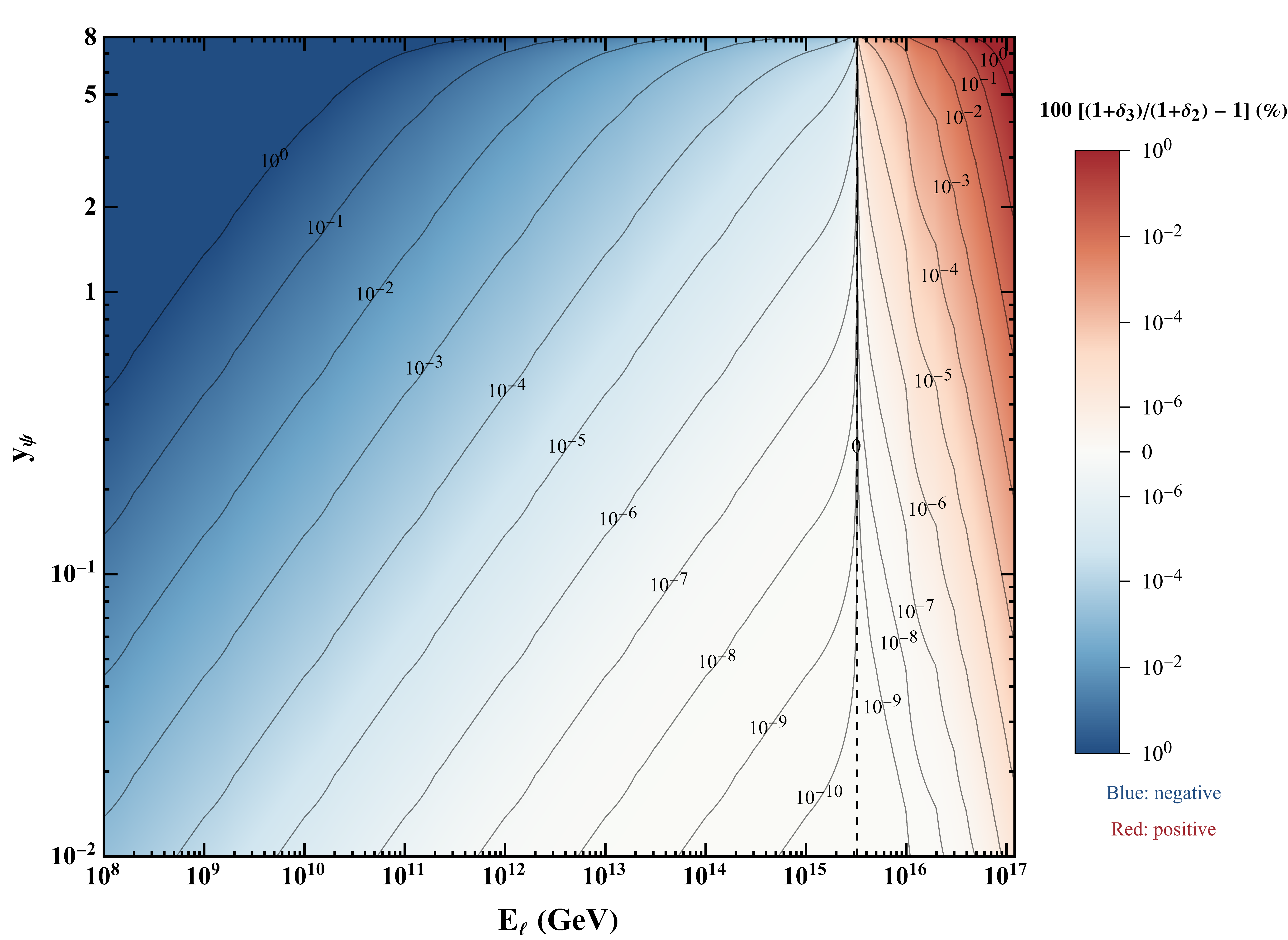}
  \caption{Percentage correction to the normalized three-body spectrum. Blue and red indicate suppression and enhancement, respectively. Contour labels give the magnitude in percent, and the dashed contour marks zero. Colors saturate at $\pm1\%$. Parameters are given in Eq.~\eqref{BenchmarkValue}.
  }
  \label{Fig6:NormalizedContour}
\end{figure}

At this energy, the relative corrections $\delta_3$ and $\delta_2$ are nearly equal. To examine the remaining correction at different energies and couplings, we consider the normalized spectrum,
\begin{equation}
  R_X(E_\ell,y_\psi)
  \equiv
  \frac{1}{\Gamma_X^{(0)}}
  \frac{d\Gamma_X^{(1)}}{dE_\ell},
  \qquad X=\mathrm{tree},\mathrm{NLO},
\end{equation}
and define its percentage correction as
\begin{align}
  \Delta_{\mathrm{norm}}(E_\ell,y_\psi)\,[\%]
  &\equiv
  100\left[
    \frac{R_{\mathrm{NLO}}}{R_{\mathrm{tree}}}-1
  \right]
  \nonumber\\
  &=100\,\frac{\delta_3(E_\ell,y_\psi)-\delta_2(y_\psi)}
                   {1+\delta_2(y_\psi)}.
\end{align}

Figure~\ref{Fig6:NormalizedContour} shows suppression in the blue region, where $\delta_3<\delta_2$, and enhancement in the red region, where $\delta_3>\delta_2$. These correspond to stronger relative suppression in the three-body and two-body channels, respectively. The normalized correction remains small at weak coupling. The zero contour corresponds to equal relative corrections, rather than vanishing loop contributions in either channel.

At large couplings, the decreasing denominator $1+\delta_2$ can amplify the normalized correction. As $\delta_2$ approaches $-1$, the truncated two-body width approaches zero and the fixed-order approximation becomes unreliable. Controlled perturbative predictions require both $|\delta_2|\ll1$ and $|\delta_3|\ll1$.

At the gravitational order retained here, the Yukawa LSZ residue factors of the external $\varphi$, $\psi$, and $\bar\psi$ states are common to both decay channels. At fixed renormalized masses and couplings, they add the same relative rate correction $\delta_{\mathrm{ext}}$ to $\delta_2$ and $\delta_3$. This common contribution cancels in the strictly NLO-expanded ratio, $R_{\mathrm{NLO}}/R_{\mathrm{tree}} =1+\delta_3-\delta_2+\mathcal O(y_\psi^4)$. We omit the external-leg residue corrections in both channels.

\subsection{Gravitational-Wave Signals}
\label{Section3GW}
Gravitons produced in $\varphi\to\psi\bar\psi G$ decays during reheating propagate freely after emission. Cosmic expansion redshifts their energies. These emissions form a statistically homogeneous and isotropic stochastic GW background. Its present-day spectrum is defined by
\begin{equation}
  \Omega_{\mathrm{GW}}(f)
  \equiv
  \frac{1}{\rho_c^0}
  \frac{d\rho_{\mathrm{GW},0}}{d\ln f},
\end{equation}
where $f$ is the observed frequency and $\rho_c^0=3M_P^2H_0^2$ is the present-day critical energy density. We use natural units, in which $E_0=2\pi f$. Introducing the photon density parameter $\Omega_{\gamma,0}=\rho_{\gamma,0}/\rho_c^0$~\cite{Planck:2018vyg}, we can rewrite the spectrum as
\begin{equation}
  \Omega_{\mathrm{GW}}(f)
  =
  \Omega_{\gamma,0}
  \frac{1}{\rho_{\gamma,0}}
  \frac{d\rho_{\mathrm{GW},0}}{d\ln E_0}.
\end{equation}

We now relate this spectrum to the GW energy density produced during reheating. We choose a final reference time $t_{\mathrm F}$, when energy injection from residual inflaton decays is negligible. The decay products are assumed to have reached thermal equilibrium by this time. The numerical condition defining $t_{\mathrm F}$ is given below. After this time, graviton energies redshift as $a^{-1}$ and the GW energy density decreases as $a^{-4}$. Thus,
\begin{equation}
  E_0=E_{\mathrm F}\frac{a_{\mathrm F}}{a_0},
\end{equation}
and 
\begin{align}
 \frac{d\rho_{\mathrm{GW},0}}{d\ln E_0}=
  \left(\frac{a_{\mathrm F}}{a_0}\right)^4
  \frac{d\rho_{\mathrm{GW},\mathrm F}}
       {d\ln E_{\mathrm F}}.
\end{align}
The subscripts $\mathrm F$ and $0$ denote quantities at $t_{\mathrm F}$ and today, respectively. Since $E_0$ is proportional to $E_{\mathrm F}$, $d\ln E_0=d\ln E_{\mathrm F}=d\ln f$.

The expansion factor $a_{\mathrm F}/a_0$ follows from entropy conservation in a comoving volume after $t_{\mathrm F}$:
\begin{equation}
  g_{*s}(T_{\mathrm F})T_{\mathrm F}^3a_{\mathrm F}^3
  =
  g_{*s,0}T_0^3a_0^3,
\end{equation}
where $g_{*s}$ counts the effective entropy degrees of freedom~\cite{Drees:2015exa} and $T_0$ is the photon temperature today. It follows that
\begin{equation}
  \frac{a_{\mathrm F}}{a_0}
  =
  \frac{T_0}{T_{\mathrm F}}
  \left[
    \frac{g_{*s,0}}{g_{*s}(T_{\mathrm F})}
  \right]^{1/3}.
\end{equation}

The radiation density at $t_{\mathrm F}$ and the photon density today are
\begin{equation}
\begin{aligned}
  \rho_{R,\mathrm F}
  =\frac{\pi^2}{30}g_*(T_{\mathrm F})T_{\mathrm F}^4,\quad
  \rho_{\gamma,0}
  =\frac{\pi^2}{15}T_0^4,
\end{aligned}
\end{equation}
where $g_*$ counts the effective energy degrees of freedom. Combining these expressions with the redshift relations gives
\begin{align}
  \Omega_{\mathrm{GW}}(f)
  ={}&
  \Omega_{\gamma,0}
  \frac{g_*(T_{\mathrm F})}{2}
  \left[
    \frac{g_{*s,0}}{g_{*s}(T_{\mathrm F})}
  \right]^{4/3}
  \nonumber\\
  &\times
  \frac{1}{\rho_{R,\mathrm F}}
  \frac{d\rho_{\mathrm{GW},\mathrm F}}
       {d\ln E_{\mathrm F}}.
  \label{GWF}
\end{align}
The last factor is the GW energy spectrum at $t_{\mathrm F}$, normalized by the radiation density. For a given observed frequency $f$, it is evaluated at
\begin{equation}
  E_{\mathrm F}
  =
  2\pi f\,
  \frac{T_{\mathrm F}}{T_0}
  \left[
    \frac{g_{*s}(T_{\mathrm F})}{g_{*s,0}}
  \right]^{1/3}.
  \label{EnergyFrequencyRelation}
\end{equation}

We take $\Omega_{\gamma,0}h^2\simeq2.47\times10^{-5}$~\cite{Planck:2018vyg} and $T_0\simeq2.34865\times10^{-13}\,\mathrm{GeV}$. The present-day degrees of freedom are
\begin{equation}
  g_{\gamma,0}=2,
  \qquad
  g_{*s,0}=\frac{43}{11}.
\end{equation}
Here $g_{\gamma,0}$ counts the photon polarizations, while $g_{*s,0}$ includes photons and relic neutrinos in the instantaneous neutrino decoupling approximation.

At $t_{\mathrm F}$, the plasma is assumed to be in thermal equilibrium at a temperature well above the electroweak scale. All SM particles can then be treated as relativistic, giving
\begin{equation}
  g_*(T_{\mathrm F})=g_{*s}(T_{\mathrm F})=106.75.
\end{equation}

We approximate the inflaton potential near its minimum by $V(\varphi)\simeq M^2\varphi^2/2$. The oscillating condensate then has negligible average pressure and behaves as nonrelativistic matter. The fermionic decay products are treated as relativistic radiation.

We use the vacuum decay rates calculated above and neglect finite-temperature corrections. Here $\rho_{\mathrm{GW}}$ denotes the GW energy density from $\varphi\to\psi\bar\psi G$ decays. Under these assumptions, the energy densities obey the Boltzmann equations
\begin{align}
  \dot\rho_\varphi+3H\rho_\varphi
  &=
  -\left(\Gamma_X^{(0)}+\Gamma_X^{(1)}\right)\rho_\varphi,
  \label{InflatonEvolution}
  \\
  \dot\rho_R+4H\rho_R
  &=
  \left(\Gamma_X^{(0)}+I_{R,X}\right)\rho_\varphi,
  \label{RadiationEvolution}
  \\
  \dot\rho_{\mathrm{GW}}+4H\rho_{\mathrm{GW}}
  &=
  I_{\mathrm{GW},X}\rho_\varphi,
  \label{GWEvolution}
\end{align}
where
\begin{align}
  I_{R,X}
  &=
  \int_{E_{\min}}^{E_{\max}}dE_\ell\,
  \frac{M-E_\ell}{M}
  \frac{d\Gamma_X^{(1)}}{dE_\ell},
  \\
  I_{\mathrm{GW},X}
  &=
  \int_{E_{\min}}^{E_{\max}}dE_\ell\,
  \frac{E_\ell}{M}
  \frac{d\Gamma_X^{(1)}}{dE_\ell}.
\end{align}

The identity $I_{R,X}+I_{\mathrm{GW},X}=\Gamma_X^{(1)}$ ensures energy conservation among the source terms. The background equations are closed by
\begin{equation}
  H^2
  =
  \frac{\rho_\varphi+\rho_R+\rho_{\mathrm{GW}}}{3M_P^2},
  \qquad
  \dot a=aH.
  \label{BackgroundClosure}
\end{equation}

We start in the inflaton-dominated oscillatory era with
\begin{equation}
\begin{aligned}
  a(t_{\mathrm I})&=a_{\mathrm I}=1,
  \qquad
  \rho_\varphi(t_{\mathrm I})=3M_P^2H_{\mathrm I}^2,
  \\
  \rho_R(t_{\mathrm I})
  &=\rho_{\mathrm{GW}}(t_{\mathrm I})=0.
\end{aligned}
\label{InitialConditions}
\end{equation}
The initial Hubble rate $H_{\mathrm I}$ depends on the inflationary model. For our benchmarks, we require $\Gamma_X^{(0)}<H_{\mathrm I}<1.9\times10^{-5}M_P$, with the upper bound taken from Ref.~\cite{Xu:2025wjq}. The same initial conditions are used at tree level and NLO.

The end of reheating is conventionally defined by the equality of the radiation and inflaton energy densities, $\rho_R(t_{\mathrm{rh}})=\rho_\varphi(t_{\mathrm{rh}})$. This equality marks the transition to radiation domination, while residual inflatons continue to decay. We therefore evolve the system to $t_{\mathrm F}$, defined numerically by
\begin{equation}
  \frac{\rho_\varphi(t_{\mathrm F})}
       {\rho_R(t_{\mathrm F})+\rho_{\mathrm{GW}}(t_{\mathrm F})}
  <\epsilon_{\mathrm{stop}},
  \qquad
  \epsilon_{\mathrm{stop}}=10^{-12}.
\end{equation}
At this point, the remaining inflaton energy is negligible relative to the total radiation density. The time $t_{\mathrm F}$ is a numerical reference epoch; we write $a_{\mathrm F}=a(t_{\mathrm F})$ and $\rho_{R,\mathrm F}=\rho_R(t_{\mathrm F})$.

For constant vacuum rates, multiplying Eq.~\eqref{RadiationEvolution} by $a^4$ and integrating gives
\begin{align}
  \rho_{R,\mathrm F}
  ={}&
  \left[\Gamma_X^{(0)}+I_{R,X}\right]
  \int_{t_{\mathrm I}}^{t_{\mathrm F}}dt\,
  \left[\frac{a(t)}{a_{\mathrm F}}\right]^4
  \rho_\varphi(t)
  \nonumber\\
  \simeq{}&
  \Gamma_X^{(0)}
  \int_{t_{\mathrm I}}^{t_{\mathrm F}}dt\,
  \left[\frac{a(t)}{a_{\mathrm F}}\right]^4
  \rho_\varphi(t).
  \label{RIntegral}
\end{align}
The second line applies when $I_{R,X}\ll\Gamma_X^{(0)}$; the full source is retained in the numerical evolution. Similarly, resolving the GW source in energy gives
\begin{align}
  \frac{d\rho_{\mathrm{GW},\mathrm F}}{d\ln E_{\mathrm F}}
  ={}&
  \int_{t_{\mathrm I}}^{t_{\mathrm F}}dt\,
  \left[\frac{a(t)}{a_{\mathrm F}}\right]^4
  \rho_\varphi(t)
  \left[
    \frac{E_\ell^2}{M}
    \frac{d\Gamma_X^{(1)}}{dE_\ell}
  \right]_{E_\ell=E_{\mathrm F}a_{\mathrm F}/a(t)}.
\end{align}
The factor $[a(t)/a_{\mathrm F}]^4$ accounts for number-density dilution and energy redshift. At fixed emission time, $dE_\ell=E_\ell\,d\ln E_{\mathrm F}$; combined with the energy carried by each graviton, this gives $E_\ell^2$. The rate is set to zero outside its allowed emission range.

We evaluate these integrals using the numerical solution of Eqs.~\eqref{InflatonEvolution}- \eqref{BackgroundClosure} with the initial conditions in Eq.~\eqref{InitialConditions}. The resulting $a(t)$ and $\rho_\varphi(t)$ determine the time-dependent source and the mapping between emission and final energies. The three-body rate is interpolated from the numerical data. The coupled solution includes the transition to radiation domination. The final radiation density determines
\begin{equation}
  T_{\mathrm F,X}
  =
  \left[
    \frac{30\rho_{R,\mathrm F}}
         {\pi^2g_*(T_{\mathrm F,X})}
  \right]^{1/4}.
\end{equation}
Thus $T_{\mathrm F,X}$ follows from the background solution and the chosen reference epoch.

Using the normalized decay rate $R_X$ defined above and the approximation in Eq.~\eqref{RIntegral}, we obtain
\begin{equation}
  \frac{1}{\rho_{R,\mathrm F}}
  \frac{d\rho_{\mathrm{GW},\mathrm F}}{d\ln E_{\mathrm F}}
  \simeq
  \frac{
    \displaystyle
    \int_{t_{\mathrm I}}^{t_{\mathrm F}}dt\,
    \left[\frac{a(t)}{a_{\mathrm F}}\right]^4
    \rho_\varphi(t)
    \left[
      \frac{E_\ell^2}{M}R_X(E_\ell)
    \right]_{E_\ell=E_{\mathrm F}a_{\mathrm F}/a(t)}
  }{
    \displaystyle
    \int_{t_{\mathrm I}}^{t_{\mathrm F}}dt\,
    \left[\frac{a(t)}{a_{\mathrm F}}\right]^4
    \rho_\varphi(t)
  }.
\end{equation}
The normalized GW spectrum is therefore a time-weighted average of $E_\ell^2R_X(E_\ell)/M$. Its weight is normalized by the denominator, and redshift is included at every emission time.

We evaluate Eq.~\eqref{GWF} separately at tree level and NLO. In terms of
\begin{equation}
  \mathcal C_X
  =
  \Omega_{\gamma,0}h^2
  \frac{g_*(T_{\mathrm F,X})}{2}
  \left[
    \frac{g_{*s,0}}{g_{*s}(T_{\mathrm F,X})}
  \right]^{4/3},
\end{equation}
the numerical spectra are
\begin{equation}
  \Omega_{\mathrm{GW},X}(f)h^2
  =
  \mathcal C_X
  \left[
    \frac{1}{\rho_{R,\mathrm F}}
    \frac{d\rho_{\mathrm{GW},\mathrm F}}{d\ln E_{\mathrm F}}
  \right]_{E_{\mathrm F}=E_{\mathrm F,X}(f)}.
  \label{PresentDayGWSpectrum}
\end{equation}
Here $E_{\mathrm F,X}(f)$ is given by Eq.~\eqref{EnergyFrequencyRelation} using the corresponding numerical temperature $T_{\mathrm F,X}$.

We use the decay parameters and emission-energy range specified in Eq.~\eqref{BenchmarkValue}. For the reheating evolution, we set $H_{\mathrm I}=10^{-5}M_P$. The broad energy range allows us to examine the energy dependence of the loop correction.

In the light-fermion limit, $\Gamma_{\mathrm{tree}}^{(0)}\simeq y_\psi^2M/(8\pi)$. For the chosen benchmark parameters, the condition $\Gamma_{\mathrm{tree}}^{(0)}<H_{\mathrm I}$ gives
\begin{equation}
  y_\psi<
  \sqrt{\frac{8\pi H_{\mathrm I}}{M}}
  \simeq0.0501.
\end{equation}
We therefore choose $y_\psi=0.05$ as the largest benchmark coupling and require $\Gamma_X^{(0)}<H_{\mathrm I}$ at both tree level and NLO. The adopted Hubble rate also satisfies $H_{\mathrm I}<1.9\times10^{-5}M_P$. The largest coupling lies close to $\Gamma_X^{(0)}\sim H_{\mathrm I}$. We solve the coupled background equations numerically for all three couplings.

\begin{figure}[htbp]
  \centering
  \includegraphics[width=0.96\linewidth]{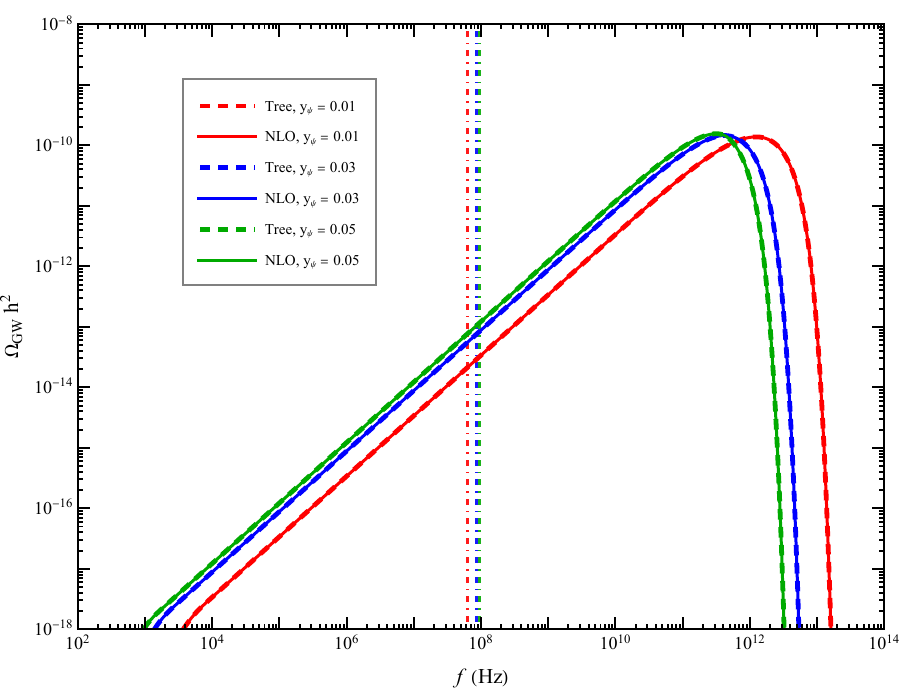}
  \caption{
    Present-day GW spectra from inflaton-decay bremsstrahlung during continuous reheating. Red, blue, and green curves correspond to $y_\psi=0.01$, $0.03$, and $0.05$, respectively. Dashed and solid curves show the tree level and NLO results. The dash-dotted vertical lines mark the corresponding initial Hubble frequencies for these couplings, from left to right. Other parameters are given in Eq.~\eqref{BenchmarkValue}.
  }
  \label{Fig7:GWSpectrum}
\end{figure}

For the GW analysis, the initial Hubble scale provides a separate frequency scale,
\begin{equation}
  f_{\mathrm I}
  =\frac{H_{\mathrm I}}{2\pi}\frac{a_{\mathrm I}}{a_0}.
\end{equation}
Modes with $f>f_{\mathrm I}$ are inside the horizon at the onset of reheating and remain inside during the subsequent decelerating expansion. The redshift history depends on $y_\psi$, so the corresponding $f_{\mathrm I}$ differs among the benchmarks. We mark these frequencies in Fig.~\ref{Fig7:GWSpectrum} and restrict our discussion to frequencies above the corresponding line. For each coupling, we use the larger of the tree-level and NLO values  of $f_{\mathrm I}$.

Figure~\ref{Fig7:GWSpectrum} shows that larger couplings shift the peaks to lower observed frequencies. A larger $y_\psi$ shortens the inflaton lifetime and raises the reheating temperature. For a fixed emission energy, the resulting redshift gives a lower frequency today. In the slow-decay regime, $\Gamma_X^{(0)}\ll H_{\mathrm I}$, this leads to the approximate scaling $f_{\mathrm{peak}}\propto y_\psi^{-1}$. At tree level, the common factor $y_\psi^2$ cancels in $R_{\mathrm{tree}}$. The differences in peak heights therefore arise from the coupling dependent background and emission history. Away from the cutoff region, the soft behavior $d\Gamma^{(1)}/dE_\ell\propto E_\ell^{-1}$ gives $\Omega_{\mathrm{GW}}\propto f$. The high-frequency decline reflects the kinematic endpoint and the distribution of emission times.

For the GW benchmarks, the decay-rate corrections are already small because the Yukawa couplings are weak. At the largest coupling, $y_\psi=0.05$, the two-body correction is only $\delta_2\simeq-3.7\times10^{-5}$. In addition, $\delta_3$ and $\delta_2$ are close over most of the emission-energy range. Their contributions therefore largely cancel in the normalized rate $R_X$, as shown in Fig.~\ref{Fig6:NormalizedContour}. This further reduces the correction to the normalized GW source.

The final GW correction also includes changes in the inflaton lifetime, the emission history, and the redshift. We include these effects by solving the background evolution and evaluating the source integral separately at tree level and NLO. For the chosen weak couplings, the resulting spectra nearly overlap in Fig.~\ref{Fig7:GWSpectrum}. Their difference is too small to be resolved clearly on the logarithmic scale.

\section{Conclusion and Outlook}
\label{Section4Conclusion}

We have studied the Yukawa-induced one-loop corrections to the decays $\varphi\to\psi\bar\psi$ and $\varphi\to\psi\bar\psi G$, and their effects on the stochastic GW background. For the chosen benchmark, the tree--loop interference suppresses both the two-body width and the three-body differential rate. The suppression becomes stronger as the Yukawa coupling increases. Figures~\ref{Fig3:TwowoBodydecaywidth} and \ref{Fig5:ThreewoBodydecaywidthE14} show the turnover of the truncated NLO rates when the negative interference becomes comparable to the tree-level contribution. Their approach to zero and subsequent unphysical negative values signal the breakdown of the fixed-order expansion. Controlled predictions require $|\delta_2|,|\delta_3|\ll1$: $\delta_2$ and $\delta_3(E_\ell,y_\psi)$ are the fractional one-loop corrections to the two-body width and the three-body differential rate $d\Gamma^{(1)}/dE_\ell$, respectively, relative to their tree-level values.

Over most of the sampled graviton-energy range, the two decay channels receive nearly equal relative corrections. Within the perturbative regime, these corrections largely cancel when the three-body spectrum is normalized by the two-body width, giving $R_{\mathrm{NLO}}/R_{\mathrm{tree}}\simeq1$, as illustrated in Fig.~\ref{Fig6:NormalizedContour}. The residual correction can have either sign, depending on which channel is relatively more suppressed. The zero contour marks equal relative corrections, rather than vanishing loop contributions in either channel. This cancellation suppresses the correction to the normalized emission spectrum entering the GW source integral. Even when this ratio is nearly unchanged, the loop-corrected absolute decay rates can modify the inflaton lifetime and background evolution, thereby changing the time distribution and redshift of GW emission. We therefore solve the coupled Boltzmann and Friedmann equations separately at tree level and NLO, and use the resulting emission histories and redshifts in the corresponding GW source integrals. The evolution includes continuous reheating and subsequent residual inflaton decays until their energy injection is negligible.

For the weak-coupling reheating benchmarks considered here, the tree-level and NLO GW spectra remain nearly indistinguishable on logarithmic axes even after changes in the reheating history are included. This weak sensitivity reflects both the small decay-rate corrections and their cancellation in the normalized emission spectrum, illustrated in Fig.~\ref{Fig6:NormalizedContour}. For example, with $M=0.1M_P$ and $H_{\mathrm I}=10^{-5}M_P$, the adopted condition $\Gamma_X^{(0)}<H_{\mathrm I}$ restricts $y_\psi\lesssim0.05$; Fig.~\ref{Fig7:GWSpectrum} shows the near overlap for $y_\psi=0.01$, $0.03$, and $0.05$. The discussion is restricted to $f>f_{\mathrm I}$, to the right of the corresponding dash-dotted vertical lines in Fig.~\ref{Fig7:GWSpectrum}, where the modes are inside the horizon at the onset of reheating. The same figure shows the peaks shifting to lower frequencies as the coupling increases; in the slow-decay regime, this approximately follows $f_{\mathrm{peak}}\propto y_\psi^{-1}$. The soft regions of these spectra exhibit $\Omega_{\mathrm{GW}}\propto f$ away from the cutoff.

These results use vacuum decay rates, with external-leg residue (LSZ) and finite-temperature corrections omitted. The common Yukawa LSZ contribution cancels in the normalized decay spectrum at strict NLO, while it can still affect the absolute decay rates and reheating history. A consistent treatment of these residue corrections in the decay rates and background evolution is left for future work.

A useful next step is to clarify the analytic origin and range of validity of the cancellation in $R_X$. Soft-graviton factorization provides a natural starting point~\cite{Gervais:2017soft}, while finite-energy terms and the hierarchy $m/M$ may control departures from it. Deriving the leading noncancelling contribution would identify where the normalized spectrum retains sensitivity to Yukawa loop effects.

Further extensions include finite-temperature and nonequilibrium effects, such as thermal masses, Pauli blocking, and incomplete thermalization, to test the robustness of the vacuum cancellation during reheating~\cite{DrewesKang:2013reheating}. Embedding the corrected decay source in a GW background with other production channels, including inflaton annihilation and radiation scattering~\cite{Xu:2025wjq}, together with a treatment of modes near $f_{\mathrm I}$, would help establish its role in the total spectrum and extend the present frequency range.

\section{Acknowledgments}
This research is supported in part by the National Natural Science Foundation of China under Grant Nos. 12535002, 12588101 and 12505076, and the Ningbo Science \& Technology Bureau under program grant No. 2024DJRC010009. AlexKen was also supported by funding from the China Scholarship Council (CSC) with grant number 202008620074.
\bibliographystyle{apsrev4-1}
\bibliography{reff}
\onecolumngrid
\appendix
\section{Passarino--Veltman conventions and amplitude reduction}
\label{AppendixPVReduction}

This appendix summarizes the PV conventions and amplitude reduction.
\subsection{Definitions and ordered arguments}
\label{AppendixPVconventions}

Following the conventions of Ref.~\cite{Denner:1991kt}, we define
\begin{equation}
\begin{aligned}
  I_N^{\mu_1\cdots\mu_P}
  &=
  \mathcal N_\epsilon
  \int d^D k'\,
  \frac{
    {k'}^{\mu_1}\cdots {k'}^{\mu_P}
  }{
    \prod_{a=0}^{N-1}\Delta_a
  },\quad \mathcal N_\epsilon
  =
  \frac{(2\pi\mu_R)^{4-D}}{\mathrm{i}\pi^2},
  \qquad D=4-2\epsilon,
\end{aligned}
\label{AppendixPVDef}
\end{equation}
where
\begin{equation}
  \Delta_a
  =
  (k'+Q_a)^2-m_a^2+\mathrm{i}\varepsilon,
  \qquad Q_0=0.
\end{equation}
Here, $N$ is the number of propagators and $P$ the tensor rank. The scale $\mu_R$ keeps the mass dimension of the integrals independent of $D$. Table~\ref{TablePVnumber} lists the integral notation for different values of $N$ and $P$. Only $N=1,\ldots,4$ are included, since our loop integrals contain at most four propagators.

\begin{table}[tbp]
\centering
\caption{
Number of propagators $N$ and tensor rank $P$ of the one-loop Passarino--Veltman integrals.
}
\label{TablePVnumber}

\begingroup
\small
\renewcommand{\arraystretch}{1.15}
\setlength{\tabcolsep}{5pt}

\begin{tabular}{ccc}
\hline
Number of propagators $N$
&
Tensor rank $P$
&
Integral notation
\\
\hline

$1$ (tadpole) & $0$ & $A_0$ \\
             & $1$ & $A^\mu=0$ \\
             & $2$ & $A^{\mu\nu}$ \\
             & $3$ & $A^{\mu\nu\rho}=0$ \\
             & $4$ & $A^{\mu\nu\rho\sigma}$ \\

\hline

$2$ (bubble) & $0$ & $B_0$ \\
            & $1$ & $B^\mu$ \\
            & $2$ & $B^{\mu\nu}$ \\
            & $3$ & $B^{\mu\nu\rho}$ \\
            & $4$ & $B^{\mu\nu\rho\sigma}$ \\

\hline

$3$ (triangle) & $0$ & $C_0$ \\
              & $1$ & $C^\mu$ \\
              & $2$ & $C^{\mu\nu}$ \\
              & $3$ & $C^{\mu\nu\rho}$ \\
              & $4$ & $C^{\mu\nu\rho\sigma}$ \\

\hline

$4$ (box) & $0$ & $D_0$ \\
          & $1$ & $D^\mu$ \\
          & $2$ & $D^{\mu\nu}$ \\
          & $3$ & $D^{\mu\nu\rho}$ \\
          & $4$ & $D^{\mu\nu\rho\sigma}$ \\

\hline
\end{tabular}

\endgroup
\end{table}

We next give the corresponding Lorentz decompositions. For one-point integrals, odd-rank tensors vanish. The rank-two and rank-four tensors read
\begin{align}
  A^{\mu\nu}
  &=
  g^{\mu\nu}A_{00},
  \\
  A^{\mu\nu\rho\sigma}
  &=
  g^{(\mu\nu}g^{\rho\sigma)}A_{0000}.
\end{align}

For two-point integrals, we use $b=Q_1$.the tensor decompositions are
\begin{align}
  B^\mu
  &=
  b^\mu B_1,
  \label{eq:B-rank1-decomposition}
  \\
  B^{\mu\nu}
  &=
  g^{\mu\nu}B_{00}
  +b^\mu b^\nu B_{11},
  \label{eq:B-rank2-decomposition}
  \\
  B^{\mu\nu\rho}
  &=
  g^{(\mu\nu}b^{\rho)}B_{001}
  +b^\mu b^\nu b^\rho B_{111},
  \label{eq:B-rank3-decomposition}
  \\
  B^{\mu\nu\rho\sigma}
  &=
  g^{(\mu\nu}g^{\rho\sigma)}B_{0000}
  +
  g^{(\mu\nu}b^\rho b^{\sigma)}B_{0011}
  +
  b^\mu b^\nu b^\rho b^\sigma B_{1111}.
  \label{eq:B-rank4-decomposition}
\end{align}
For triangle integrals, we use $r_i=Q_i$ ($i=1,2$). The tensor decompositions are
\begin{align}
  C^\mu
  &=
  \sum_{i=1}^{2}r_i^\mu C_i,
  \\
  C^{\mu\nu}
  &=
  g^{\mu\nu}C_{00}
  +
  \sum_{i,j=1}^{2}r_i^\mu r_j^\nu C_{ij},
  \\
  C^{\mu\nu\rho}
  &=
  \sum_{i=1}^{2}g^{(\mu\nu}r_i^{\rho)}C_{00i}
  +
  \sum_{i,j,k=1}^{2}
  r_i^\mu r_j^\nu r_k^\rho C_{ijk},
  \\
  C^{\mu\nu\rho\sigma}
  &=
  g^{(\mu\nu}g^{\rho\sigma)}C_{0000}
  +
  \sum_{i,j=1}^{2}
  g^{(\mu\nu}r_i^\rho r_j^{\sigma)}C_{00ij}+
  \sum_{i,j,k,l=1}^{2}
  r_i^\mu r_j^\nu r_k^\rho r_l^\sigma C_{ijkl}.
\end{align}


For box integrals, we use $R_i=Q_i$ ($i=1,2,3$). The corresponding decompositions are
\begin{align}
  D^\mu
  &=
  \sum_{i=1}^{3}R_i^\mu D_i,
  \\
  D^{\mu\nu}
  &=
  g^{\mu\nu}D_{00}
  +
  \sum_{i,j=1}^{3}R_i^\mu R_j^\nu D_{ij},
  \\
  D^{\mu\nu\rho}
  &=
  \sum_{i=1}^{3}g^{(\mu\nu}R_i^{\rho)}D_{00i}
  +
  \sum_{i,j,k=1}^{3}
  R_i^\mu R_j^\nu R_k^\rho D_{ijk},
  \\
  D^{\mu\nu\rho\sigma}
  &=
  g^{(\mu\nu}g^{\rho\sigma)}D_{0000}
  +
  \sum_{i,j=1}^{3}
  g^{(\mu\nu}R_i^\rho R_j^{\sigma)}D_{00ij}
  +
  \sum_{i,j,k,l=1}^{3}
  R_i^\mu R_j^\nu R_k^\rho R_l^\sigma D_{ijkl}.
\end{align}


The coefficient functions are symmetric in their momentum indices. Parentheses denote the unnormalized sums defined below. Here, $K_1=b$ for bubbles, $K_i=r_i$ for triangles, and $K_i=R_i$ for boxes:
\begin{align}
  g^{(\mu\nu}K_i^{\rho)}
  &\equiv
  g^{\mu\nu}K_i^\rho
  +g^{\mu\rho}K_i^\nu
  +g^{\nu\rho}K_i^\mu,
  \\
  g^{(\mu\nu}g^{\rho\sigma)}
  &\equiv
  g^{\mu\nu}g^{\rho\sigma}
  +g^{\mu\rho}g^{\nu\sigma}+
  g^{\mu\sigma}g^{\nu\rho},
  \\
  g^{(\mu\nu}K_i^\rho K_j^{\sigma)}
  &\equiv
  g^{\mu\nu}K_i^\rho K_j^\sigma
  +g^{\mu\rho}K_i^\nu K_j^\sigma+
  g^{\mu\sigma}K_i^\nu K_j^\rho
  +g^{\nu\rho}K_i^\mu K_j^\sigma
  \nonumber\\
  &\quad+
  g^{\nu\sigma}K_i^\mu K_j^\rho
  +g^{\rho\sigma}K_i^\mu K_j^\nu.
\end{align}

The kinematic and mass arguments were suppressed in the decompositions above. We now specify their order. For two-point functions, the argument order is
\begin{equation}
  B_{\cdots}(b^2;m_0^2,m_1^2).
\end{equation}

Triangle functions are written as
$C_{\cdots}(\mathcal K_C;\mathcal M_C)$, where
\begin{equation}
  \mathcal K_C
  =
  \bigl(r_1^2,(r_2-r_1)^2,r_2^2\bigr),
  \quad
  \mathcal M_C
  =
  \bigl(m_0^2,m_1^2,m_2^2\bigr).
\end{equation}
Box functions are written as $D_{\cdots}(\mathcal K_D;\mathcal M_D)$, where
\begin{equation}
  \mathcal K_D
  =
  \bigl(
    R_1^2,(R_2-R_1)^2,(R_3-R_2)^2,
    R_3^2,R_2^2,(R_3-R_1)^2
  \bigr),
  \quad
  \mathcal M_D
  =
  \bigl(m_0^2,m_1^2,m_2^2,m_3^2\bigr).
\end{equation}

These argument orders apply to both scalar integrals and tensor coefficients. Momentum shifts and propagator permutations require consistent transformations of the tensor basis and coefficients.

\subsection{Reduction of the two-body vertex}
\label{AppendixPVTwoBodyReduction}

Consider $\varphi(k)\to\psi(p,s)\bar\psi(q,s')$, with
\begin{equation}
  k=p+q,\qquad
  k^2=M^2,\qquad
  p^2=q^2=m^2.
\end{equation}

The one-loop diagrams are shown on the right-hand side of Fig.~\ref{Fig1:TwoBodydecay}. The vertex amplitude reads
\begin{align}
  \mathrm{i}\mathcal M_{\mathrm{loop}}
  &=
  (-\mathrm{i}y_\psi)^3\mu_R^{4-D}
  \int\frac{d^Dk'}{(2\pi)^D}\,
  \frac{\mathrm{i}}{k'^2-M^2+\mathrm{i}\varepsilon}
  \nonumber\\
  &\quad\times
  \frac{\mathrm{i}}
  {(k'+p)^2-m^2+\mathrm{i}\varepsilon}
  \frac{\mathrm{i}}
  {(k'-q)^2-m^2+\mathrm{i}\varepsilon}
  \nonumber\\
  &\quad\times
  \bar u(p,s)
  \left(k'^2+4m\cancel{k'}+4m^2\right)
  v(q,s').
\end{align}

Here, $k'$ denotes the loop momentum. We abbreviate the propagator denominators as
\begin{equation}
\begin{aligned}
  \Delta_0
  &=k'^2-M^2+\mathrm{i}\varepsilon,
  \\
  \Delta_1
  &=(k'+p)^2-m^2+\mathrm{i}\varepsilon,
  \\
  \Delta_2
  &=(k'-q)^2-m^2+\mathrm{i}\varepsilon.
\end{aligned}
\end{equation}
We use Eq.~\eqref{AppendixPVDef} to rewrite the loop integrals. The amplitude becomes
\begin{align}
  \mathrm{i}\mathcal M_{\mathrm{loop}}
  &=
  \frac{y_\psi^3\mu_R^{4-D}}
       {(2\pi)^D\mathcal N_\epsilon}
  \bar u(p,s)
  \Bigl[
    g_{\mu\nu}I_3^{\mu\nu}
    +4m\gamma_\mu I_3^\mu
  \nonumber+
    4m^2 I_3
  \Bigr]v(q,s')
  \nonumber\\
  &=
  \frac{\mathrm{i}y_\psi^3}{16\pi^2}
  \bar u(p,s)
  \Bigl[
    g_{\mu\nu}I_3^{\mu\nu}
    +4m\gamma_\mu I_3^\mu
  +
    4m^2 I_3
  \Bigr]v(q,s').
\end{align}
Here, $I_3$ denotes the scalar integral with $P=0$. All three integrals have the denominators $\Delta_0$, $\Delta_1$, and $\Delta_2$. The contracted rank-two integral can be reduced further. Using $k'^2=(k'^2-M^2)+M^2$, we find
\begin{align}
  g_{\mu\nu}I_3^{\mu\nu}
  &=
  \mathcal N_\epsilon
  \int d^Dk'\,
  \frac{k'^2}{\Delta_0\Delta_1\Delta_2}
  \nonumber\\
  &=
  \mathcal N_\epsilon
  \int d^Dk'\,
  \frac{1}{\Delta_1\Delta_2}
  +M^2 I_3
  \nonumber\\
  &=
  B_0(M^2;m^2,m^2)+M^2 I_3.
\end{align}
The two-point function follows after the shift $k''=k'+p$. Using $I_3=C_0$ and $I_3^\mu=C^\mu$, the amplitude becomes
\begin{align}
  \mathrm{i}\mathcal M_{\mathrm{loop}}
  &=
  \frac{\mathrm{i}y_\psi^3}{16\pi^2}
  \bar u(p,s)
  \Bigl[
    B_0(M^2;m^2,m^2)+
    (M^2+4m^2)C_0(\mathcal K_C;\mathcal M_C)
    +4m\gamma_\mu C^\mu(\mathcal K_C;\mathcal M_C)
  \Bigr]v(q,s').
\end{align}

The triangle functions carry the ordered arguments
\begin{equation}
  \mathcal K_C
  =(m^2,M^2,m^2),
  \quad
  \mathcal M_C
  =(M^2,m^2,m^2).
\end{equation}

For this routing, $r_1=p$ and $r_2=-q$.
The vector integral therefore satisfies
\begin{equation}
  C^\mu=p^\mu C_1-q^\mu C_2.
\end{equation}
The on-shell Dirac equations give
\begin{align}
  \bar u(p,s)\gamma_\mu C^\mu v(q,s')
  &=
  \bar u(p,s)
  \left(\cancel p\,C_1-\cancel q\,C_2\right)
  v(q,s')
  \\ \nonumber
  &=
  m(C_1+C_2)\bar u(p,s)v(q,s').
\end{align}

The equal internal fermion masses and $p^2=q^2$ imply $C_1=C_2$. The amplitude becomes
\begin{equation}
  \mathrm{i}\mathcal M_{\mathrm{loop}}
  =
  \frac{\mathrm{i}y_\psi^3}{16\pi^2}
  F_2\,\bar u(p,s)v(q,s'),
\end{equation}
where
\begin{align}
  F_2
  &=
  B_0(M^2;m^2,m^2)
  +
  (M^2+4m^2)
  C_0(\mathcal K_C;\mathcal M_C)
  +
  8m^2 C_1(\mathcal K_C;\mathcal M_C).
\end{align}
\subsection{Reduction of the radiative one-loop amplitudes}
\label{AppendixPVThreeoBodyReduction}
For $\varphi(k)\to\psi(p)\bar\psi(q)G(\ell)$, we use
\begin{equation}
  k=p+q+\ell,\qquad k^2=M^2,\qquad
  p^2=q^2=m^2,\qquad \ell^2=0,
\end{equation}
We use
\begin{equation}
  s=(p+q)^2,\qquad
  t=(p+\ell)^2,\qquad
  u=(q+\ell)^2,
\end{equation}
with $s+t+u=M^2+2m^2$. There are 24 one-loop diagrams. Six representative diagrams are shown in Fig.~\ref{Fig2:ThreewoBodydecay}. The remaining diagrams are shown in Figs.~\ref{Fig8:ThreeBodydecay2} and~\ref{Fig9:ThreeBodydecay3}. We illustrate the reduction using diagrams (2) and (3) in Fig.~\ref{Fig2:ThreewoBodydecay}.The loop momentum is $k'$. The outgoing polarization tensor satisfies
\begin{equation}
  \ell^\mu\epsilon_{\mu\nu}^{*}=0,
  \qquad
  g^{\mu\nu}\epsilon_{\mu\nu}^{*}=0.
\end{equation}

\paragraph*{Diagram (2).}

The amplitude reads
\begin{align}
  \mathrm{i}\mathcal M_{(2)}^{\mathrm{loop}}
  &=
  \frac{\mathrm{i}\kappa(-\mathrm{i}y_\psi)^3}{2}
  \mu_R^{4-D}\epsilon_{\mu\nu}^{*}
  \int\frac{d^Dk'}{(2\pi)^D}\,
  \frac{2\mathrm{i}k'^\mu k'^\nu}
       {k'^2-M^2+\mathrm{i}\varepsilon}
  \nonumber\\
  &\quad\times
  \frac{\mathrm{i}}
       {(k'-\ell)^2-M^2+\mathrm{i}\varepsilon}
  \frac{\mathrm{i}}
       {(k'+p)^2-m^2+\mathrm{i}\varepsilon}
  \nonumber\\
  &\quad\times
  \frac{\mathrm{i}}
       {(k'-\ell-q)^2-m^2+\mathrm{i}\varepsilon}
  \bar u(p)\mathcal P_{(2)}(k')v(q),
\end{align}
where
\begin{equation}
  \mathcal P_{(2)}(k')
  =
  (\cancel{k'}+2m)
  (\cancel{k'}-\cancel{\ell}+2m).
\end{equation}

We abbreviate the denominators as
\begin{equation}
\begin{aligned}
  \Delta_0^{(2)}
  &=k'^2-M^2+\mathrm{i}\varepsilon,
  \\
  \Delta_1^{(2)}
  &=(k'-\ell)^2-M^2+\mathrm{i}\varepsilon,
  \\
  \Delta_2^{(2)}
  &=(k'+p)^2-m^2+\mathrm{i}\varepsilon,
  \\
  \Delta_3^{(2)}
  &=(k'-\ell-q)^2-m^2+\mathrm{i}\varepsilon.
\end{aligned}
\end{equation}

Let $I_{4,(2)}$ denote the normalized integrals
with these four denominators.
Expanding the numerator gives
\begin{align}
  \mathcal P_{(2)}(k')
  &=
  k'^2+4m\cancel{k'}-\cancel{k'}\cancel{\ell}
  -2m\cancel{\ell}+4m^2.
\end{align}
Using Eq.~\eqref{AppendixPVDef}, we obtain
\begin{align}
  \mathrm{i}\mathcal M_{(2)}^{\mathrm{loop}}
  &=
  -\frac{\mathrm{i}\kappa y_\psi^3}{16\pi^2}
  \epsilon_{\mu\nu}^{*}\bar u(p)
  \Bigl[
    g_{\alpha\beta}I_{4,(2)}^{\mu\nu\alpha\beta}+
    (4m\gamma_\alpha-\gamma_\alpha\cancel{\ell})
    I_{4,(2)}^{\mu\nu\alpha}+
    (4m^2\mathbf 1-2m\cancel{\ell})
    I_{4,(2)}^{\mu\nu}
  \Bigr]v(q).
\end{align}

The contracted rank-four integral satisfies
\begin{equation}
  g_{\alpha\beta}I_{4,(2)}^{\mu\nu\alpha\beta}
  =
  J_{3,(2)}^{\mu\nu}
  +M^2I_{4,(2)}^{\mu\nu},
\end{equation}
where
\begin{equation}
  J_{3,(2)}^{\mu\nu}
  =
  \mathcal N_\epsilon
  \int d^Dk'\,
  \frac{k'^\mu k'^\nu}
    {\Delta_1^{(2)}\Delta_2^{(2)}}\Delta_3^{(2)}.
\end{equation}

We shift $k''=k'-\ell$. The triangle basis is then
\begin{equation}
  r_1=p+\ell,\qquad r_2=-q.
\end{equation}
The shifted numerator gives
\begin{align}
  J_{3,(2)}^{\mu\nu}
  &=
  C_{(2)}^{\mu\nu}
  +\ell^\mu C_{(2)}^\nu
  +\ell^\nu C_{(2)}^\mu+
  \ell^\mu\ell^\nu C_0^{(2)}.
\end{align}
The last three terms vanish after polarization contraction.

The box basis is
\begin{equation}
  R_1=-\ell,\qquad
  R_2=p,\qquad
  R_3=-\ell-q.
\end{equation}
The ordered arguments are
\begin{align}
  C_X^{(2)}
  &=
  C_X(t,M^2,m^2;M^2,m^2,m^2),
  \\
  D_X^{(2)}
  &=
  D_X\bigl(
    0,t,M^2,u,m^2,m^2;
    M^2,M^2,m^2,m^2
  \bigr).
\end{align}
Here, $X$ denotes the coefficient indices.

For the box tensors,
$I_{4,(2)}^{\cdots}=D_{(2)}^{\cdots}$, we have
\begin{align}
  \mathrm{i}\mathcal M_{(2)}^{\mathrm{loop}}
  &=
  -\frac{\mathrm{i}\kappa y_\psi^3}{16\pi^2}
  \epsilon_{\mu\nu}^{*}\bar u(p)
  \Bigl[
    C_{(2)}^{\mu\nu}\mathbf +
    D_{(2)}^{\mu\nu}
    \bigl((M^2+4m^2)\mathbf 1-2m\cancel{\ell}\bigr)+
    D_{(2)}^{\mu\nu\alpha}
    (4m\gamma_\alpha-\gamma_\alpha\cancel{\ell})
  \Bigr]v(q).
\end{align}


\paragraph*{Diagram (3).}

The amplitude reads
\begin{align}
  \mathrm{i}\mathcal M_{(3)}^{\mathrm{loop}}
  &=
  \frac{(-\mathrm{i}\kappa)(-\mathrm{i}y_\psi)^3}{8}
  \mu_R^{4-D}\epsilon_{\mu\nu}^{*}
  \int\frac{d^Dk'}{(2\pi)^D}\,
  \frac{\mathrm{i}}{k'^2-M^2+\mathrm{i}\varepsilon}
  \nonumber\\
  &\quad\times
  \frac{\mathrm{i}}
       {(k'+p)^2-m^2+\mathrm{i}\varepsilon}
  \frac{\mathrm{i}}
       {(k'+p+\ell)^2-m^2+\mathrm{i}\varepsilon}
  \nonumber\\
  &\quad\times
  \frac{\mathrm{i}}
       {(k'-q)^2-m^2+\mathrm{i}\varepsilon}
  \,4(k'+p)^\mu
  \bar u(p)\mathcal P_{(3)}^\nu(k')v(q),
\end{align}
where
\begin{align}
  \mathcal P_{(3)}^\nu(k')
  &=
  (\cancel{k'}+2m)\gamma^\nu
  (\cancel{k'}+X_p+m)(\cancel{k'}+2m), \quad\text{with}\quad X_p=\cancel p+\cancel{\ell}.
\end{align}

The denominators are
\begin{equation}
\begin{aligned}
  \Delta_0^{[3]}
  &=k'^2-M^2+\mathrm{i}\varepsilon,
  \\
  \Delta_1^{(3)}
  &=(k'+p)^2-m^2+\mathrm{i}\varepsilon,
  \\
  \Delta_2^{(3)}
  &=(k'+p+\ell)^2-m^2+\mathrm{i}\varepsilon,
  \\
  \Delta_3^{(3)}
  &=(k'-q)^2-m^2+\mathrm{i}\varepsilon.
\end{aligned}
\end{equation}

We define the Dirac coefficients
\begin{align}
  \mathcal A^p
  &=(M^2+2m^2)\mathbf 1+2mX_p,
  \nonumber\\
  \mathcal A_\alpha^p
  &=3m\gamma_\alpha+X_p\gamma_\alpha,
  \nonumber\\
  \mathcal B^p
  &=(4m^3-mM^2)\mathbf 1+4m^2X_p,
  \nonumber\\
  \mathcal B_\alpha^p
  &=(4m^2-M^2)\gamma_\alpha
    +2mX_p\gamma_\alpha
    -2m\gamma_\alpha X_p,
  \nonumber\\
  \mathcal B_{\alpha\beta}^p
  &=-\gamma_\alpha X_p\gamma_\beta.
\end{align}
The numerator then satisfies
\begin{align}
  \mathcal P_{(3)}^\nu(k')
  &=
  (k'^2-M^2)(\cancel{k'}-m)\gamma^\nu+
  2k'^\nu
  \bigl(\mathcal A^p+k'^\alpha\mathcal A_\alpha^p\bigr)+
  \gamma^\nu
  \bigl(
    \mathcal B^p
    +k'^\alpha\mathcal B_\alpha^p
    +k'^\alpha k'^\beta\mathcal B_{\alpha\beta}^p
  \bigr).
\end{align}

The first term cancels $\Delta_0^{(3)}$. We denote its remaining tensor integrals by
\begin{equation}
  J_{3,(3)}^{\alpha_1\cdots\alpha_P}
  =
  \mathcal N_\epsilon
  \int d^Dk'\,
  \frac{{k'}^{\alpha_1}\cdots{k'}^{\alpha_P}}
       {\Delta_1^{(3)}\Delta_2^{(3)}\Delta_3^{(3)}},
\end{equation}
with $P=0,1,2$. The box tensors $I_{4,(3)}$ contain all four denominators.

The normalized amplitude is
\begin{equation}
  \mathrm{i}\mathcal M_{(3)}^{\mathrm{loop}}
  =
  \frac{\mathrm{i}\kappa y_\psi^3}{32\pi^2}
  \epsilon_{\mu\nu}^{*}
  \bar u(p)\Gamma_{(3)}^{\mu\nu}v(q),
\end{equation}
where
\begin{align}
  \Gamma_{(3)}^{\mu\nu}
  &=
  \Bigl[
    (J_{3,(3)}^{\mu\alpha}
     +p^\mu J_{3,(3)}^\alpha)\gamma_\alpha-
    m(J_{3,(3)}^\mu+p^\mu J_{3,(3)})
  \Bigr]\gamma^\nu+
  2\mathcal A^p
  (I_{4,(3)}^{\mu\nu}+p^\mu I_{4,(3)}^\nu)+
  2\mathcal A_\alpha^p
  (I_{4,(3)}^{\mu\nu\alpha}
   +p^\mu I_{4,(3)}^{\nu\alpha})
  \nonumber\\
  &\quad+
  \gamma^\nu\mathcal B^p
  (I_{4,(3)}^\mu+p^\mu I_{4,(3)})+
  \gamma^\nu\mathcal B_\alpha^p
  (I_{4,(3)}^{\mu\alpha}
   +p^\mu I_{4,(3)}^\alpha)+
  \gamma^\nu\mathcal B_{\alpha\beta}^p
  (I_{4,(3)}^{\mu\alpha\beta}
   +p^\mu I_{4,(3)}^{\alpha\beta}).
\end{align}

For the triangle, we shift $k''=k'+p$. Its basis is
\begin{equation}
  r_1=\ell,\qquad r_2=-(p+q).
\end{equation}
The box basis is
\begin{equation}
  R_1=p,\qquad R_2=p+\ell,\qquad R_3=-q.
\end{equation}
The ordered arguments are
\begin{align}
  C_X^{(3)}
  &=
  C_X(0,M^2,s;m^2,m^2,m^2),
  \\
  D_X^{(3)}
  &=
  D_X\bigl(
    m^2,0,M^2,m^2,t,s;
    M^2,m^2,m^2,m^2
  \bigr).
\end{align}

The shifted triangle satisfies
\begin{align}
  J_{3,(3)}^\mu+p^\mu J_{3,(3)}
  &=C_{(3)}^\mu,
  \\
  J_{3,(3)}^{\mu\alpha}
  +p^\mu J_{3,(3)}^\alpha
  &=C_{(3)}^{\mu\alpha}
    -p^\alpha C_{(3)}^\mu.
\end{align}
Using $\bar u(p)\cancel p=m\bar u(p)$, its contribution becomes
\begin{equation}
  \bar u(p)
  \bigl(
    C_{(3)}^{\mu\alpha}\gamma_\alpha
    -2mC_{(3)}^\mu
  \bigr)\gamma^\nu v(q).
\end{equation}

Using $I_{4,(3)}=D_{(3)}$, we obtain the PV form. Inside the on-shell spinor chain,
\begin{align}
  \Gamma_{(3)}^{\mu\nu}
  &=
  (C_{(3)}^{\mu\alpha}\gamma_\alpha
   -2mC_{(3)}^\mu)\gamma^\nu+
  2\mathcal A^p
  (D_{(3)}^{\mu\nu}+p^\mu D_{(3)}^\nu)+
  2\mathcal A_\alpha^p
  (D_{(3)}^{\mu\nu\alpha}
   +p^\mu D_{(3)}^{\nu\alpha})
  \nonumber\\
  &\quad+
  \gamma^\nu\mathcal B^p
  (D_{(3)}^\mu+p^\mu D_0^{(3)})+
  \gamma^\nu\mathcal B_\alpha^p
  (D_{(3)}^{\mu\alpha}
   +p^\mu D_{(3)}^\alpha)+
  \gamma^\nu\mathcal B_{\alpha\beta}^p
  (D_{(3)}^{\mu\alpha\beta}
   +p^\mu D_{(3)}^{\alpha\beta}).
\end{align}
The order of the Dirac matrices is retained throughout. The remaining diagrams are reduced in the same way.Their sum gives Eq.~\eqref{ThreeBodyAmpLoop}.
\subsection{Ultraviolet subtraction}
\label{AppendixPVUVsubtraction}

We extract the UV poles of the summed amplitude with \texttt{PaVeUVPart} in \texttt{FeynCalc}~\cite{Shtabovenko:2020gxv}. This function implements the general formulas for the UV divergent parts of one-loop tensor integrals. We then set $D=4 -2\epsilon$ and identify the coefficient of $1/\epsilon$. The amplitude is written as
\begin{equation}
  \mathcal M_{\mathrm{loop}}^{(1)}
  =
  \mathcal R_{\mathrm{UV}}\Delta_{\mathrm{UV}}
  +
  \mathcal M_{\mathrm{fin}}^{(1)}
  +
  \mathcal O(\epsilon),
\end{equation}
where $\mathcal R_{\mathrm{UV}}$ is the UV pole coefficient and
\begin{equation}
  \Delta_{\mathrm{UV}}
  =
  \frac{1}{\epsilon}
  -\gamma_{\mathrm E}
  +\ln(4\pi).
\end{equation}
The $\overline{\mathrm{MS}}$ subtraction gives
\begin{equation}
  \mathcal M_{\mathrm{loop,ren}}^{(1)}
  =
  \lim_{\epsilon\to0}
  \left[
    \mathcal M_{\mathrm{loop}}^{(1)}
    -
    \mathcal R_{\mathrm{UV}}\Delta_{\mathrm{UV}}
  \right].
\end{equation}
All $D$-dependent prefactors are expanded before taking the four-dimensional limit. Finite terms from their products with UV poles are retained.

The same prescription defines the finite form factors. For $f\in\{a_i,b_i,c_i,d_i\}$, we use
\begin{equation}
  \hat f
  =
  \lim_{\epsilon\to0}
  \left[
    f-r_f\Delta_{\mathrm{UV}}
  \right],
\end{equation}
where $r_f$ is the coefficient of $1/\epsilon$ in $f$. The common amplitude prefactor is excluded from $f$ and $r_f$.

For the two-body form factor $F_2$, only $B_0$ contains a UV pole. Its pole coefficient is
\begin{equation}
  r_{B_0}=1,
  \qquad
  r_{F_2}=1.
\end{equation}
We define
\begin{equation}
  B_0^{\mathrm{fin}}
  =
  \lim_{\epsilon\to0}
  \left[
    B_0-\Delta_{\mathrm{UV}}
  \right].
\end{equation}
The subtracted form factor is therefore
\begin{align}
  F_2^{\mathrm{ren}}
  &=
  B_0^{\mathrm{fin}}(M^2;m^2,m^2)
  +
  (M^2+4m^2)
  C_0(\mathcal K_C;\mathcal M_C)
  +
  8m^2
  C_1(\mathcal K_C;\mathcal M_C).
\end{align}

 Using $s+t+u=M^2+2m^2$, we obtain
\begin{align}
  r_{a_1}
  &=-
  \frac{2m^2+t}{2(m^2-t)^2},
  &
  r_{a_2}
  &=
  -\frac{2m^2+u}{2(m^2-u)^2},
  \\
  r_{b_1}
  &=
  \frac{3m}{4(m^2-t)},
  &
  r_{b_2}
  &=
  \frac{3m}{4(m^2-u)}.
\end{align}
The scalar coefficients satisfy
\begin{align}
  r_{c_1}
  &=
  \frac{2(M^2+s-12m^2)}{(M^2-s)^2},
  \\
  r_{c_2}
  &=
  \frac{M^2+s-12m^2}{(M^2-s)^2}
  +
  \frac{2m^2+u}{(m^2-u)^2},
  \\
  r_{c_3}
  &=
  \frac{M^2+s-12m^2}{(M^2-s)^2}
  +
  \frac{2m^2+t}{(m^2-t)^2}.
\end{align}
The remaining coefficients are UV finite:
\begin{equation}
  r_{d_1}=r_{d_2}=r_{d_3}=0.
\end{equation}

The finite PV functions retain their dependence on $\mu_R$. They are evaluated numerically using \texttt{LoopTools}.
\subsection{Remaining One-Loop Diagrams}
\label{AppendixPVThreeBodydecay}

\begin{figure}[htbp]
  \centering
  \includegraphics[width=0.75\linewidth]{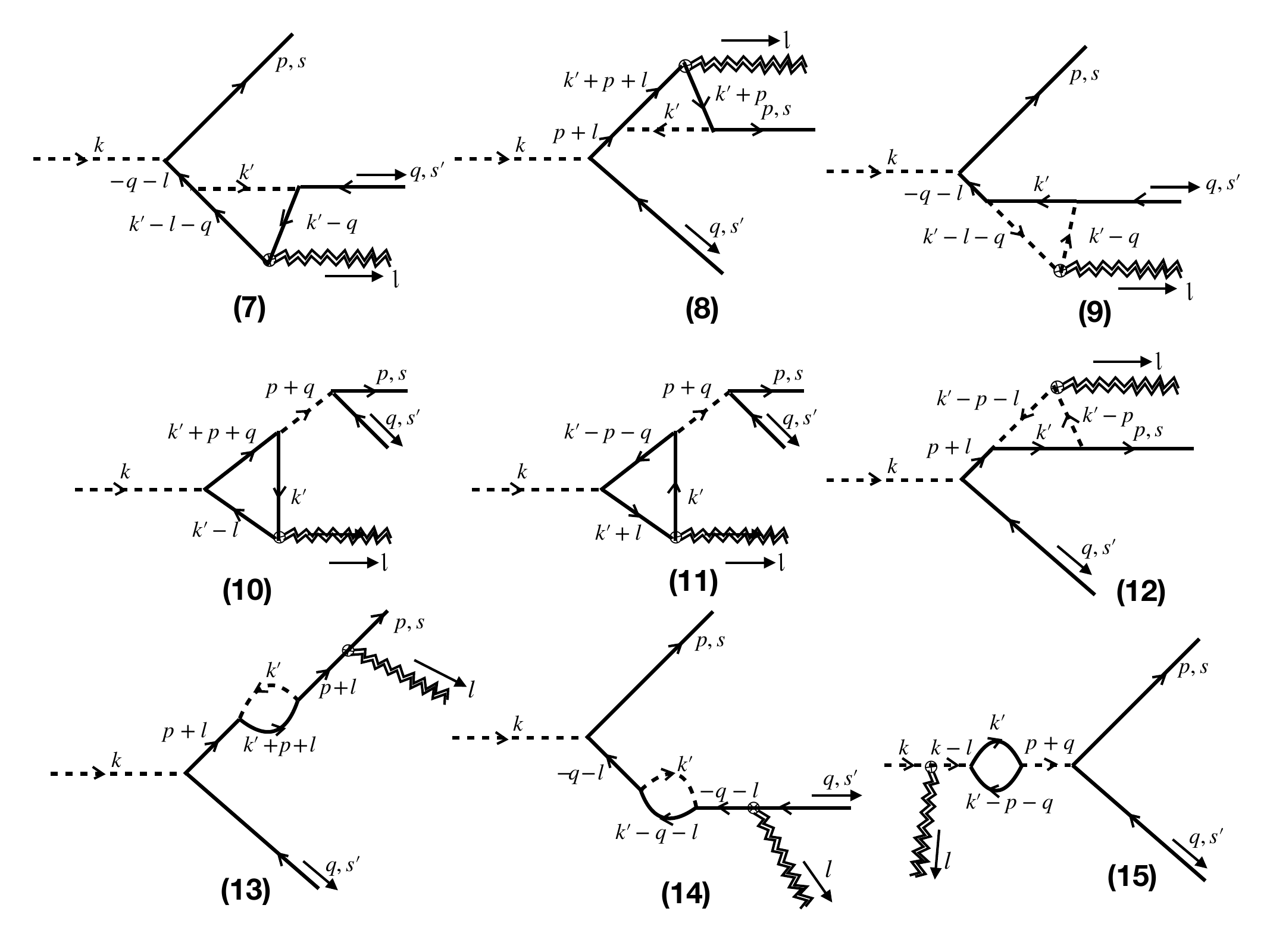}
 \caption{
  One-loop diagrams (7)--(15) contributing to $\varphi\to\psi\bar\psi G$.
}
  \label{Fig8:ThreeBodydecay2}
\end{figure}

\begin{figure}[htbp]
  \centering
  \includegraphics[width=0.75\linewidth]{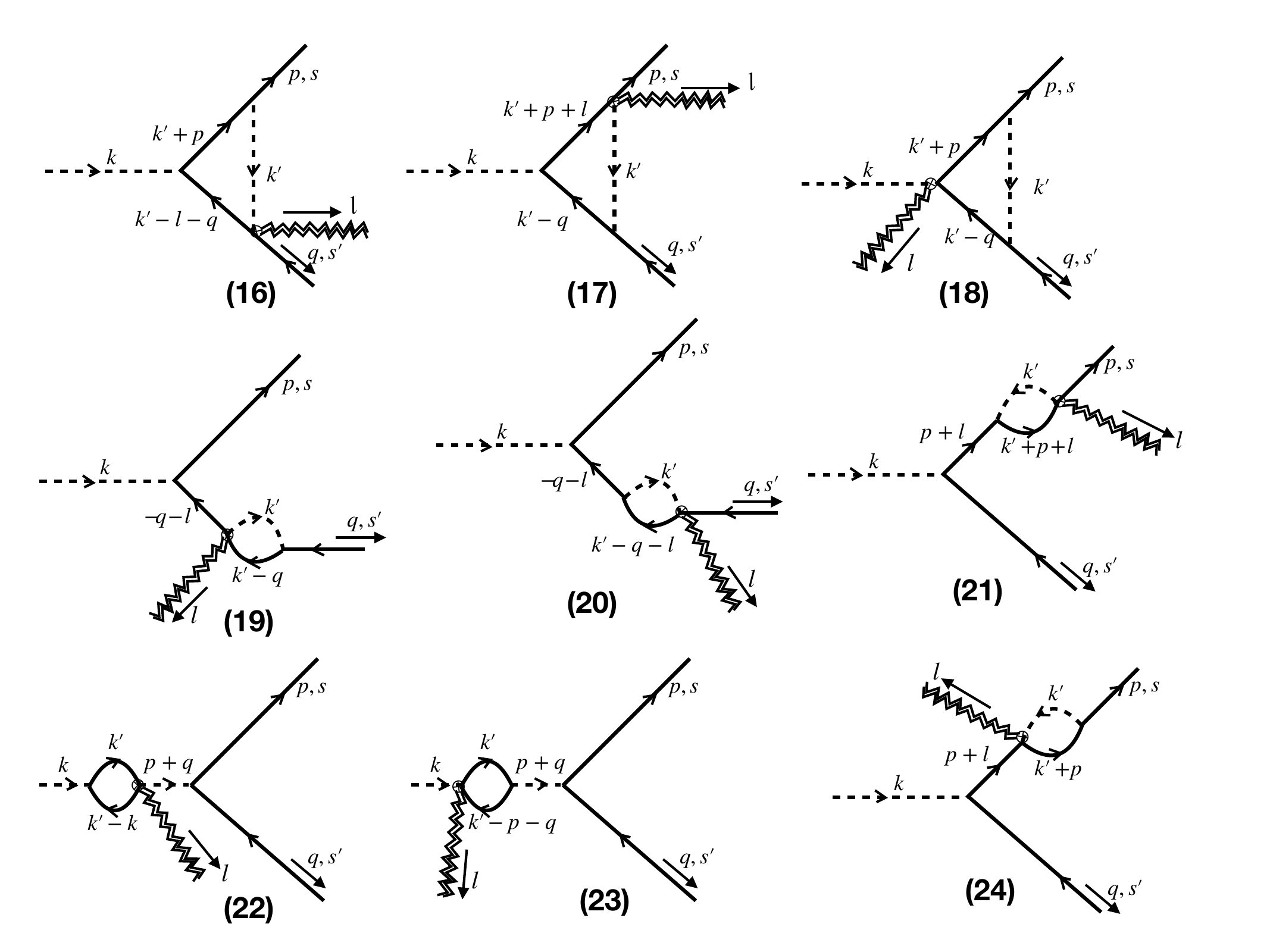}
  \caption{
  One-loop diagrams (16)--(24) contributing to $\varphi\to\psi\bar\psi G$.
}
  \label{Fig9:ThreeBodydecay3}
\end{figure}

Figures~\ref{Fig8:ThreeBodydecay2} and~\ref{Fig9:ThreeBodydecay3} show the remaining one-loop diagrams for $\varphi\to\psi\bar\psi G$. Their numbering continues from Fig.~\ref{Fig2:ThreewoBodydecay}.

\subsection{Independent form factors}
\label{AppendixPVFormFactors}

The six independent form factors are listed below. We use $s=M^2+2m^2-t-u$. The others follow from the interchange relations given in the main text.
\begin{align}
a_1(t,u)=&\frac{(m^2+t)\left(A_0(m^2)-A_0(M^2)\right)-(m^4-M^2m^2+6tm^2+t^2-M^2t)B_0(t,m^2,M^2)}{4(m^2-t)^2t}\\ \nonumber
&+\frac{B_0(M^2,m^2,m^2)+M^2C_0(m^2,t,M^2,m^2,M^2,m^2)-(4m^2-M^2)C_1(m^2,t,0,m^2,M^2,m^2)}{2(m^2-t)} \\ \nonumber
&+\frac{-2m^2C_1(m^2,t,M^2,m^2,M^2,m^2)-C_{00}(0,m^2,t,m^2,m^2,M^2)}{m^2-t}\\ \nonumber
&+\frac{-2C_{001}(m^2,t,0,m^2,M^2,m^2)+2C_{001}(m^2,t,0,M^2,m^2,M^2)}{m^2-t}\\ \nonumber
&-\frac{1}{2}\left(C_1(M^2,t,m^2,m^2,m^2,M^2)-M^2D_1(m^2,m^2,0,M^2,s,t,m^2,M^2,m^2,m^2)\right)\\ \nonumber
&+\frac{1}{2}M^2\left(D_1(m^2,M^2,0,m^2,t,s,M^2,m^2,m^2,m^2)-D_1(m^2,M^2,0,m^2,u,s,M^2,m^2,m^2,m^2)\right)\\ \nonumber
&-\frac{1}{2}\left(C_{12}(0,t,m^2,m^2,m^2,M^2)+(m^2-t)D_{12}(0,M^2,m^2,m^2,s,t,m^2,m^2,m^2,M^2)\right)\\ \nonumber
&+\frac{1}{2}\left((m^2-u)D_{12}(0,M^2,m^2,m^2,s,u,m^2,m^2,m^2,M^2)-(m^2-t)D_{12}(0,t,m^2,s,m^2,M^2,m^2,m^2,M^2,m^2)\right)\\ \nonumber
&-D_{00}(0,m^2,m^2,M^2,t,s,m^2,m^2,M^2,m^2)-2m^2D_{11}(m^2,m^2,0,M^2,s,t,m^2,M^2,m^2,m^2)\\ \nonumber
&-2m^2D_{12}(m^2,m^2,M^2,0,s,t,m^2,M^2,m^2,m^2)+2m^2D_{12}(m^2,m^2,M^2,0,s,u,m^2,M^2,m^2,m^2)\\ \nonumber
&-2D_{001}(m^2,m^2,0,M^2,s,t,m^2,M^2,m^2,m^2)-2D_{001}(m^2,M^2,0,m^2,t,s,M^2,m^2,m^2,m^2)\\ \nonumber
&+2D_{001}(m^2,M^2,0,m^2,u,s,M^2,m^2,m^2,m^2)+2D_{001}(m^2,M^2,m^2,0,u,t,M^2,m^2,m^2,M^2)
\end{align}

\begin{align}
b_1(t,u)=&\frac{m\left(-A_0(m^2)+A_0(M^2)+(m^2-M^2+3t)B_0(t,m^2,M^2)\right)}{4(m^2-t)t}\\  \nonumber
&+\frac{1}{2}m\bigg(C_0(m^2,m^2,s,m^2,M^2,m^2)-C_0(m^2,u,M^2,m^2,M^2,m^2)+2C_1(m^2,s,m^2,M^2,m^2,m^2)\\ \nonumber
&+C_1(m^2,t,0,m^2,M^2,m^2)+C_1(m^2,t,M^2,m^2,M^2,m^2)-C_1(m^2,u,M^2,m^2,M^2,m^2)\\ \nonumber
&-C_1(M^2,t,m^2,m^2,m^2,M^2)-C_1(M^2,u,m^2,m^2,m^2,M^2)+(m^2-t)D_1(m^2,m^2,0,M^2,s,t,m^2,M^2,m^2,m^2)\\ \nonumber
&+(m^2-t)D_1(m^2,M^2,0,m^2,t,s,M^2,m^2,m^2,m^2)-(m^2-u)D_1(m^2,M^2,0,m^2,u,s,M^2,m^2,m^2,m^2)\\ \nonumber
&-C_{11}(m^2,t,0,m^2,M^2,m^2)+2(m^2-t)D_{11}(m^2,m^2,0,M^2,s,t,m^2,M^2,m^2,m^2)\\ \nonumber
&-(t-u)D_{11}(m^2,M^2,0,m^2,t,s,M^2,m^2,m^2,m^2)-(t-u)D_{11}(m^2,M^2,0,m^2,u,s,M^2,m^2,m^2,m^2)\\ \nonumber
&+(2m^2-3t+u)D_{12}(m^2,m^2,M^2,0,s,t,m^2,M^2,m^2,m^2)-2(m^2-u)D_{12}(m^2,m^2,M^2,0,s,u,m^2,M^2,m^2,m^2)\\ \nonumber
&+16D_{001}(m^2,m^2,0,M^2,s,t,m^2,M^2,m^2,m^2)+16D_{001}(m^2,M^2,0,m^2,t,s,M^2,m^2,m^2,m^2)\\ \nonumber
&-16D_{001}(m^2,M^2,0,m^2,u,s,M^2,m^2,m^2,m^2)-16D_{001}(m^2,M^2,m^2,0,u,t,M^2,m^2,m^2,M^2)\bigg)
\end{align}

\begin{align}
c_1(t,u)=&-\frac{
  4(DM^2+Ds-2s)A_0(m^2)
}{
  (D-1)M^2(M^2-s)^2
}
+\frac{
  2(-2Dm^2-4m^2+DM^2-M^2+Ds+Dt+Du)
  B_0(M^2,m^2,m^2)
}{
  (D-1)M^2(M^2-s)
}\\ \nonumber
&-\frac{4(4m^2-s)B_0(s,m^2,m^2)}{(s-M^2)^2}-\frac{(8m^2+3M^2-s)C_0(m^2,m^2,s,m^2,M^2,m^2)}{M^2-s}\\ \nonumber
&-\frac{2(8m^2+M^2-s)C_1(m^2,s,m^2,M^2,m^2,m^2)}{M^2-s}+\frac{4(6m^2+M^2-s+t+u)C_{11}(M^2,s,0,m^2,m^2,m^2)}{M^2-s}\\ \nonumber
&+\frac{32C_{001}(M^2,s,0,m^2,m^2,m^2)}{M^2-s}+\frac{8(M^2+s)C_{111}(M^2,s,0,m^2,m^2,m^2)}{M^2-s}+8C_{112}(M^2,s,0,m^2,m^2,m^2)\\ \nonumber
&-C_1(m^2,t,M^2,m^2,M^2,m^2)-(m^2-t)D_{11}(m^2,m^2,0,M^2,s,t,m^2,M^2,m^2,m^2)\\ \nonumber
&-2(m^2-M^2-u)D_{11}(m^2,M^2,0,m^2,t,s,M^2,m^2,m^2,m^2)+2(m^2+M^2-u)D_{11}(m^2,M^2,0,m^2,u,s,M^2,m^2,m^2,m^2)\\ \nonumber
&-(s-3M^2)D_{12}(m^2,m^2,M^2,0,s,t,m^2,M^2,m^2,m^2)+2(m^2+M^2-u)D_{12}(m^2,m^2,M^2,0,s,u,m^2,M^2,m^2,m^2)\\ \nonumber
&-2(4m^2+M^2)D_{12}(m^2,M^2,m^2,0,t,u,M^2,m^2,m^2,M^2)-2(m^2-u)D_{111}(m^2,M^2,0,m^2,t,s,M^2,m^2,m^2,m^2)\\ \nonumber
&+2(m^2-u)D_{111}(m^2,M^2,0,m^2,u,s,M^2,m^2,m^2,m^2)-8m^2D_{112}(m^2,m^2,M^2,0,s,t,m^2,M^2,m^2,m^2)\\ \nonumber
&-2(3m^2+u)D_{112}(m^2,m^2,M^2,0,s,u,m^2,M^2,m^2,m^2)-2(3m^2+u)D_{112}(m^2,M^2,m^2,0,t,u,M^2,m^2,m^2,M^2)\\ \nonumber
&-8m^2D_{112}(m^2,M^2,m^2,0,u,t,M^2,m^2,m^2,M^2)-2(5m^2-u)D_{112}(M^2,m^2,m^2,0,t,s,m^2,m^2,M^2,m^2)\\ \nonumber
&-4(m^2+u)D_{112}(M^2,m^2,m^2,0,u,s,m^2,m^2,M^2,m^2)
\end{align}

\begin{align}
c_2(t,u)={}&
-\frac{A_0(m^2)}
{(D-1)M^2(M^2-s)^2(m^2-u)^2}
\Bigl\{
-M^6+2sM^4-s^2M^2-4s(m^2-u)^2
\\ \nonumber
&\qquad
+D\bigl[
2(M^2+s)m^4
-4(M^2+s)um^2
+M^2(M^2-s)^2
+2(M^2+s)u^2
\bigr]
\Bigr\}
\\ \nonumber
&-\frac{B_0(M^2,m^2,m^2)}
{(D-1)M^2(M^2-s)(m^2-u)}
\Bigl\{
2(D+2)m^4
-\bigl[(D-1)M^2+4u+D(s+t+3u)\bigr]m^2
\\ \nonumber
&\qquad
+(D-1)M^4
-(D-1)M^2(s-u)
+Du(s+t+u)
\Bigr\}
+\frac{A_0(M^2)}{(m^2-u)^2}
-\frac{2(4m^2-s)B_0(s,m^2,m^2)}
{(M^2-s)^2}
\\ \nonumber
&+\frac{(4m^2-M^2)B_0(u,m^2,M^2)}
{(m^2-u)^2}
-\frac{(4m^2+M^2)
C_0(m^2,m^2,s,m^2,M^2,m^2)}
{M^2-s}
+C_0(m^2,t,M^2,m^2,M^2,m^2)
\\ \nonumber
&-\frac{M^2
C_0(m^2,u,M^2,m^2,M^2,m^2)}
{m^2-u}
-\frac{8m^2
C_1(m^2,s,m^2,M^2,m^2,m^2)}
{M^2-s}
+\frac{4m^2
C_1(m^2,u,M^2,m^2,M^2,m^2)}
{m^2-u}\\ \nonumber
&+\frac{(4m^2-M^2)
C_{11}(m^2,u,0,m^2,M^2,m^2)}
{m^2-u}
-\frac{(4m^2-M^2)
C_{11}(m^2,u,0,M^2,m^2,M^2)}
{m^2-u}
\\ \nonumber
&+\frac{2(6m^2+M^2-s+t+u)
C_{11}(M^2,s,0,m^2,m^2,m^2)}
{M^2-s}
+\frac{16C_{001}(M^2,s,0,m^2,m^2,m^2)}
{M^2-s}
\\ \nonumber
&+\frac{4(-2m^2+2s+t+u)
C_{111}(M^2,s,0,m^2,m^2,m^2)}
{M^2-s}
-\frac{4(2m^2-t-u)
C_{112}(M^2,s,0,m^2,m^2,m^2)}
{M^2-s}
\\ \nonumber
&+C_1(m^2,t,M^2,m^2,M^2,m^2)
+C_1(M^2,t,m^2,m^2,m^2,M^2)
+C_1(M^2,u,m^2,m^2,m^2,M^2)
\\ \nonumber
&+(m^2+M^2-u)
D_{11}(m^2,m^2,0,M^2,s,u,m^2,M^2,m^2,m^2)
-(m^2-M^2-u)
D_{11}(m^2,M^2,0,m^2,t,s,M^2,m^2,m^2,m^2)
\\ \nonumber
&+(m^2+M^2-u)
D_{11}(m^2,M^2,0,m^2,u,s,M^2,m^2,m^2,m^2)
+(4m^2+M^2)
D_{11}(m^2,M^2,m^2,0,t,u,M^2,m^2,m^2,M^2)
\\ \nonumber
&-(m^2-t)
D_{12}(m^2,m^2,M^2,0,s,u,m^2,M^2,m^2,m^2)
+2(m^2+M^2-u)
D_{12}(m^2,M^2,0,m^2,s,u,M^2,m^2,m^2,m^2)
\\ \nonumber
&-(3m^2+u)
D_{111}(m^2,m^2,0,M^2,s,u,m^2,M^2,m^2,m^2)
-(m^2-u)
D_{111}(m^2,M^2,0,m^2,t,s,M^2,m^2,m^2,m^2)
\\ \nonumber
&+(m^2-u)
D_{111}(m^2,M^2,0,m^2,u,s,M^2,m^2,m^2,m^2)
+(3m^2+u)
D_{111}(m^2,M^2,m^2,0,t,u,M^2,m^2,m^2,M^2)
\\ \nonumber
&-(5m^2+3u)
D_{112}(m^2,m^2,M^2,0,s,u,m^2,M^2,m^2,m^2)
+4m^2
D_{112}(m^2,M^2,m^2,0,t,u,M^2,m^2,m^2,M^2)
\\ \nonumber
&-4m^2
D_{112}(M^2,m^2,m^2,0,t,s,m^2,m^2,M^2,m^2)
-(m^2+3u)
D_{112}(M^2,m^2,m^2,0,u,s,m^2,m^2,M^2,m^2).\nonumber
\end{align}

\begin{align}
d_1(t,u)=&m\bigg[D_1(m^2,M^2,0,m^2,t,s,M^2,m^2,m^2,m^2)-D_1(m^2,M^2,0,m^2,u,s,M^2,m^2,m^2,m^2)\\ \nonumber
&-4D_{11}(m^2,M^2,0,m^2,t,s,M^2,m^2,m^2,m^2)+4D_{11}(m^2,M^2,0,m^2,u,s,M^2,m^2,m^2,m^2)\\ \nonumber
&-3D_{12}(m^2,m^2,M^2,0,s,t,m^2,M^2,m^2,m^2)+3D_{12}(m^2,m^2,M^2,0,s,u,m^2,M^2,m^2,m^2)\\ \nonumber
&-2\bigg(2D_{12}(m^2,M^2,m^2,0,t,u,M^2,m^2,m^2,M^2)+2D_{111}(m^2,M^2,0,m^2,t,s,M^2,m^2,m^2,m^2)\\ \nonumber
&-2D_{111}(m^2,M^2,0,m^2,u,s,M^2,m^2,m^2,m^2)+D_{112}(m^2,m^2,M^2,0,s,t,m^2,M^2,m^2,m^2)\\  \nonumber
&-D_{112}(m^2,m^2,M^2,0,s,u,m^2,M^2,m^2,m^2)+4D_{112}(m^2,M^2,0,m^2,t,s,M^2,m^2,m^2,m^2) \\ \nonumber
&-4D_{112}(m^2,M^2,0,m^2,u,s,M^2,m^2,m^2,m^2)+3D_{112}(m^2,M^2,m^2,0,t,u,M^2,m^2,m^2,M^2)\\ \nonumber
&+D_{112}(m^2,M^2,m^2,0,u,t,M^2,m^2,m^2,M^2)+3D_{112}(M^2,m^2,m^2,0,t,s,m^2,m^2,M^2,m^2)\\ \nonumber
&-3D_{112}(M^2,m^2,m^2,0,u,s,m^2,m^2,M^2,m^2)+4D_{123}(0,m^2,M^2,m^2,u,t,M^2,M^2,m^2,m^2)\\ \nonumber
&+4D_{123}(0,M^2,m^2,m^2,s,t,m^2,m^2,m^2,M^2)-4D_{123}(0,M^2,m^2,m^2,s,u,m^2,m^2,m^2,M^2)
 \bigg)\bigg]
\end{align}

\begin{align}
d_2(t,u)=&\frac{m}{(m^2-t)}\bigg[C_1(m^2,t,0,m^2,M^2,m^2)+2C_{11}(m^2,t,0,M^2,m^2,M^2)-C_{111}(m^2,t,0,m^2,M^2,m^2)\\ \nonumber
&+C_{111}(m^2,t,0,M^2,m^2,M^2)+(m^2-t)\bigg(D_{1}(m^2,m^2,0,M^2,s,t,m^2,M^2,m^2,m^2)\\ \nonumber
&\hspace{0.3cm}+D_1(m^2,M^2,0,m^2,t,s,M^2,m^2,m^2,m^2)-D_{11}(m^2,M^2,0,m^2,t,s,M^2,m^2,m^2,m^2)\\ \nonumber
&\hspace{0.3cm}+3D_{11}(m^2,M^2,0,m^2,u,s,M^2,m^2,m^2,m^2)+2D_{11}(m^2,M^2,m^2,0,u,t,M^2,m^2,m^2,M^2)\\  \nonumber
&\hspace{0.3cm}-D_{12}(m^2,m^2,M^2,0,s,t,m^2,M^2,m^2,m^2)-D_{111}(m^2,m^2,0,M^2,s,t,m^2,M^2,m^2,m^2)\\ \nonumber
&\hspace{0.3cm}-2D_{111}(m^2,M^2,0,m^2,t,s,M^2,m^2,m^2,m^2)+2D_{111}(m^2,M^2,0,m^2,u,s,M^2,m^2,m^2,m^2)\\ \nonumber
&\hspace{0.3cm}+D_{111}(m^2,M^2,m^2,0,u,t,M^2,m^2,m^2,M^2)-4D_{112}(m^2,m^2,M^2,0,s,t,m^2,M^2,m^2,m^2)\\ \nonumber
&\hspace{0.3cm}-4D_{112}(m^2,M^2,0,m^2,t,s,M^2,m^2,m^2,m^2)+4D_{112}(m^2,M^2,0,m^2,u,s,M^2,m^2,m^2,m^2)\\ \nonumber
&\hspace{0.3cm}+3D_{112}(m^2,M^2,m^2,0,u,t,M^2,m^2,m^2,M^2)-4D_{112}(m^2,t,0,s,M^2,m^2,m^2,M^2,m^2,m^2)\\ \nonumber
&\hspace{0.3cm}+4D_{112}(m^2,t,m^2,u,0,M^2,M^2,m^2,M^2,m^2)-5D_{112}(M^2,m^2,m^2,0,t,s,m^2,m^2,M^2,m^2)\\ \nonumber
&\hspace{0.3cm}+D_{112}(M^2,m^2,m^2,0,u,s,m^2,m^2,M^2,m^2)-8D_{123}(0,M^2,m^2,m^2,s,t,m^2,m^2,m^2,M^2)
\bigg)
\bigg]
\end{align}

\section{Graviton Polarization Sum}
\label{AppendixGP}

We follow the graviton polarization conventions of Ref.~\cite{Barman:2023ymn}. The metric is $\eta_{\mu\nu}=\mathrm{diag}(1,-1,-1,-1)$. For an outgoing graviton with momentum $\ell^\mu (E_\ell,\boldsymbol{\ell})$, $\ell^2=0$ and $|\boldsymbol{\ell}|=E_\ell$. The two physical helicities are labelled by $\lambda=\pm2$.

The polarization tensors are symmetric, transverse, and traceless:
\begin{align}
  \epsilon_{\mu\nu}(\ell,\lambda)
  &=\epsilon_{\nu\mu}(\ell,\lambda),
  \nonumber\\
  \ell^\mu\epsilon_{\mu\nu}(\ell,\lambda)&=0,
  \nonumber\\
  \eta^{\mu\nu}\epsilon_{\mu\nu}(\ell,\lambda)&=0.
\end{align}
We choose a spatial transverse-traceless basis with $\epsilon_{0\mu}=0$ and normalize the tensors as
\begin{equation}
  \epsilon_{\mu\nu}^{*}(\ell,\lambda)
  \epsilon^{\mu\nu}(\ell,\lambda')
  =\delta_{\lambda\lambda'}.
\end{equation}
The polarization sum is performed in four dimensions.

Introducing the auxiliary null vector
\begin{equation}
  \bar\ell^\mu=(E_\ell,-\boldsymbol{\ell}),
  \qquad
  \bar\ell^2=0,
  \qquad
  \ell\cdot\bar\ell=2E_\ell^2,
\end{equation}
we define the transverse projector
\begin{equation}
  \Pi_{\mu\nu}
  =
  \eta_{\mu\nu}
  -
  \frac{
    \ell_\mu\bar\ell_\nu+\bar\ell_\mu\ell_\nu
  }{\ell\cdot\bar\ell}.
\end{equation}
The sum over the two physical graviton polarizations is
\begin{align}
  \mathcal P_{\mu\nu,\rho\sigma}
  &\equiv
  \sum_{\lambda=\pm2}
  \epsilon_{\mu\nu}^{*}(\ell,\lambda)
  \epsilon_{\rho\sigma}(\ell,\lambda)
  \nonumber\\
  &=
  \frac{1}{2}
  \big(
    \Pi_{\mu\rho}\Pi_{\nu\sigma}
    +\Pi_{\mu\sigma}\Pi_{\nu\rho}
    -\Pi_{\mu\nu}\Pi_{\rho\sigma}
  \big).
\end{align}

\section{Feynman Rules for Relevant Vertices}
\label{AppendixFeynmanRules}

We collect the graviton--matter vertices used in the calculation. The gravitational coupling is $\kappa=2/M_P$. For both vertices, $p_3$ is the incoming matter momentum, $p_2$ is the outgoing matter momentum, and $p_1$ is the outgoing graviton momentum. Momentum conservation gives $p_3=p_2+p_1$.

The graviton--fermion vertex is given by
\begin{align}
\label{InteractionVertexFermionGraviton}
\nonumber
\hspace{-1mm}\mathcal{V}^{(p_{3},\mathrm{I});(p_{2},\mathrm{J});(p_{1},(ab))}=\frac{-\text{i}\kappa}{8}\bigg((p_{3}\!+\!p_{2})^{a}\gamma^{b}+(p_{3}\!+\!p_{2})^{b}\gamma^{a}-2\eta^{ab}((p_{2}\!+\!p_{3})_{a_{1}}\gamma^{a_{1}}\!-\!2MI)\bigg)_{\mathrm{J}}^{~\mathrm{I}}
\end{align}

The graviton and scalar vertex is given by
\begin{align*}
\mathcal{V}^{(p_3);(p_2);(p_1,(ab))}
=
\frac{\mathrm{i}\kappa}{2}
\Bigl[
 (p_2)^a (p_3)^b
 +(p_2)^b (p_3)^a
 -\eta^{ab}\,p_2\!\cdot p_3
 +\eta^{ab}M^{2}
\Bigr].
\end{align*}

\end{document}